\ifdefined\pdfminorversion
\fi
\documentclass[sigconf,nonacm,10pt]{acmart}
\usepackage{algorithm}
\usepackage{algorithmic}
\usepackage{graphicx}
\usepackage{amsmath}
\usepackage{array}
\usepackage{multirow}
\usepackage{tabularx}
\usepackage{placeins}
\usepackage{xspace}
\usepackage{comment}
\usepackage{xcolor}
\usepackage{geometry}
\usepackage{booktabs,graphicx}
\setcopyright{none}
\newcommand{\system}{Q-MUSE\xspace}
\newcommand{\core}{Q-MUSE-Core\xspace}
\newcommand{\vect}[1]{\boldsymbol{#1}}
\newcommand{\best}[1]{\textbf{#1}}

\newcolumntype{Y}{>{\raggedright\arraybackslash}p{0.23\columnwidth}}
\makeatletter
\@ACM@balancefalse
\makeatother

\begin{document}
\raggedbottom
\title{Q-MUSE: Auditing Semantic Leakage from 5~Hz Sensor Interfaces with Measurement-Aware Uncertainty}

\author{Tarikul Islam Tamiti}
\affiliation{%
  \institution{George Mason University}
  \city{Fairfax}
  \state{Virginia}
  \country{United States}
}
\email{ttamiti@gmu.edu}

\author{Sajid Fardin Dipto}
\affiliation{%
  \institution{George Mason University}
  \city{Fairfax}
  \state{Virginia}
  \country{United States}
}
\email{sdipto@gmu.edu}

\author{Jannat Jahan Pretosi}
\affiliation{%
  \institution{Rajshahi University of Engineering and Technology}
  \city{Rajshahi}
  \country{Bangladesh}
}
\email{jannatpretosi67@gmail.com}

\author{Hridoy Kundu}
\affiliation{%
  \institution{Rajshahi University of Engineering and Technology}
  \city{Rajshahi}
  \country{Bangladesh}
}
\email{hridoy.ruet.eee19@gmail.com}

\author{Anomadarshi Barua}
\affiliation{%
  \institution{George Mason University}
  \city{Fairfax}
  \state{Virginia}
  \country{United States}
}
\email{abarua8@gmu.edu}

\begin{abstract}

Motion sensors and accelerometers in smart phones and
embedded systems use as low as 5 Hz sampling rate to prevent eavesdropping and side channel attacks. However, recent Watch the Rhythm paper, for the first time, shows that attackers can still do semantic inference, such as digit classification, scene recognition, etc., from as low as 5 Hz sampling rate. At an extremely low sampling rate of 5 Hz, many distinct high-rate signals exhibit nearly identical 5 Hz observations. This falls under the many-to-one mapping problem, which introduces label/class ambiguity and causes information-loss under uncertainty. However, recent paper does not use any dedicated uncertainty-aware module in its classical prediction model to provide a guarded correction as a feedback under uncertainty. To provide uncertainty-aware feedback to classical predictors/classifiers, we seek
solutions in quantum uncertainty algorithms as quantum algorithms may provide an efficient way to model measurement uncertainty through the probabilistic and entangled structure of the quantum state. We quantify the uncertainty effect using the Born entropy and design Quantum Measurement Uncertainty for SEmantic Leakage (Q-MUSE) to describe measurement spread or uncertainty that exist in 5-Hz sensor stream. Then, this uncertainty is fused with the evidential vacuity to provide a feedback to classical models/predictors for a guarded correction. Q-MUSE is extensively tested on activity, emotion, gender, speaker, digit, and command classification tasks. We show that  Q-MUSE outperforms diverse classical models and Watch the Rhythm paper. This indicates that the uncertainty feedback from the Q-MUSE provides enough inductive bias to classical models for guarded correction under uncertainty at 5 Hz sensor stream.

\end{abstract}



\maketitle

\section{Introduction and Related Work}

Motion sensors and accelerometers in smart phones and embedded systems have long been used as a medium for side channel attacks \cite{hu2022accear, wang2024vibspeech, han2017pitchin, ba2020learning, anand2018speechless, michalevsky2014gyrophone,gao2023inertiear,liang2023accmyrinx}. Speech vibration can be captured by accelerometers or motion sensors in embedded systems. Therefore, an attacker can reconstruct speech-correlated information from sensor data. To prevent this side channel attacks and also to protect user privacy, Android 12 limits the sampling rate of motion sensors to 200 Hz unless the app explicitly declares the $HIGH\_SAMPLING\_RATE\_SENSORS$ permission. However, attackers can still target the 200 Hz sampling frequency and can reconstruct acoustic information \cite{hu2022accear, wang2024vibspeech, gao2023inertiear,liang2023accmyrinx}. To prevent adversaries from exploiting motion sensors for eavesdropping,  manufacturers may further reduce sensor sampling rates. On current Android devices, the default motion sensor delay settings (NORMAL, UI, GAME, and FASTEST) yield sampling rates of 5 Hz, 15 Hz, 50 Hz, and 100–200 Hz, respectively \cite{yao2024watch}. However, recent \emph{Watch the Rhythm}~\cite{yao2024watch} paper, for the first time, shows that attackers can still do semantic inference, such as digit classification, scene recognition, etc., from as low as 5 Hz sampling rate.

The \emph{Watch the Rhythm}~\cite{yao2024watch} uses a random forest classifier with Pause Rhythm and Intensity Rhythm features  to detect signal envelopes and does semantic inference. However, this paper has not explicitly addressed the following points:

\textbf{A)} At an extremely low sampling rate of 5 Hz, many distinct high-rate signals exhibit nearly identical 5 Hz observations. This falls under the many-to-one mapping problem, which introduces label/class ambiguity and causes information-loss under uncertainty. The \emph{Watch the Rhythm} paper uses a simple random forest classifier for predicting class/labels without handling the information uncertainty at the extremely low 5 Hz rate. \emph{In other words, the paper does not use any dedicated uncertainty-aware module in its random-forest prediction model to provide a guarded correction as a feedback under uncertainty.}

\textbf{B)} The \emph{Watch the Rhythm} only considers Pause Rhythm and Intensity Rhythm features without proper ranking. \emph{In other words, the paper does not explore other statistical,  modulation, cross-axis coupling, magnitude dynamics, advanced envelope features and does not use an automatic ranking mechanism to select top features for its random forest classifier.}

\textbf{C)} The \emph{Watch the Rhythm} paper only focuses on speech side channel attacks. It does not prove that their work can handle other tasks similarly, such as activity detection, emotion detection, and command detection from 5 Hz sampling. \emph{In other words, they did not generalize their methodology in broad-range datasets and non-acoustic problems.}

To address the above limitations, we propose \textbf{{Q}}uantum-\textbf{{M}}easurement \textbf{{U}}ncertainty for \textbf{{SE}}mantic Leakage (\textbf{{Q-MUSE}}). The Q-MUSE addresses the above limitations as follows:

\textbf{A) Uncertainty aware feedback:} To provide  uncertainty-aware feedback to classical predictors/classifiers, we seek solutions in quantum uncertainty algorithms, as quantum algorithms may provide an efficient way to model measurement uncertainty through the probabilistic and entangled structure of the quantum state {\color{black}\cite{havlicek2019supervised,schuld2020circuit}}.  Unlike a deterministic feature representation, in which an input is mapped to a fixed point in the representation space, the quantum circuit maps the input to a state $\lvert\psi(\vect{\theta})\rangle$ that defines a probability distribution over the $m$ computational-basis states. According to the Born rule \cite{nielsen2010quantum}, the probability of observing the basis state $\lvert z\rangle$ is $p_z=|\langle z\mid\psi(\vect{\theta})\rangle|^2$. \emph{Therefore, measurement uncertainty can be characterized by the spread of this probability distribution.}  We quantify this uncertainty effect using the Born entropy \cite{nielsen2010quantum}.

Therefore, our proposed Q-MUSE uses Born-entropy to describe measurement spread or uncertainty that exist in 5-Hz sensor stream. Then, this uncertainty is fused with the evidential vacuity \cite{sensoy2018evidential} to provide a feedback to classical models/predictors for a guarded correction.

\textbf{B) Feature exploration and ranking:} Q-MUSE explores  518 features from audio envelopes: 16 direct-trace, 80 interpolation, 240 modulation-map, 26 rhythm, and 156 advanced descriptors. Then,  Q-MUSE progressively  uses training-only mutual information  to find top 80, then top 20 and then top 5 features ($518\rightarrow80\rightarrow20\rightarrow5$). The selected top 5 features are processed by 5-qubit simulated quantum circuits to provide a guarded correction as a feedback under uncertainty.

\textbf{C) Activity, emotion, and command detection:} Q-MUSE is evaluated across nine tasks from six public corpora – HARSense {\color{black}\cite{choudhury2021physique}},
HTAD {\color{black}\cite{garciaceja2021htad}}, and EmoWear {\color{black}\cite{rahmani2024emowear}} provide accelerometer-based activity and emotion detection; TAPS {\color{black}\cite{kim2026taps}}, AudioMNIST {\color{black}\cite{becker2024audiomnist}} and Speech Commands \cite{warden2018commands} provide accelerometer-based gender, speaker, digit, and command detection.  These diverse datasets and sensor modalities allow the quantum representation hypothesis to be tested across heterogeneous tasks.

We show that our quantum-based uncertainty model Q-MUSE outperforms  classical models/predictors, such as random forest, logistic regression, convolution network (CNN), multilayer perceptron,  XGBoost, Physics-regularized
MLP, CNN + BiGRU + BiLSTM, and Transformer models. This indicates that the uncertainty feedback
from the Q-MUSE provides enough inductive bias to the classical models for guarded correction under uncertainty.

Therefore, the main finding is that severe rate reduction (i.e, 5 Hz) still leaves exploitable semantics. Moreover, an important modeling finding is that the quantum measurement route supplies useful and task-dependent advantages. %

\begin{figure}[t]
  \centering
  \includegraphics[
    width=0.46\textwidth,
    trim=6 4 6 4,
    clip
  ]{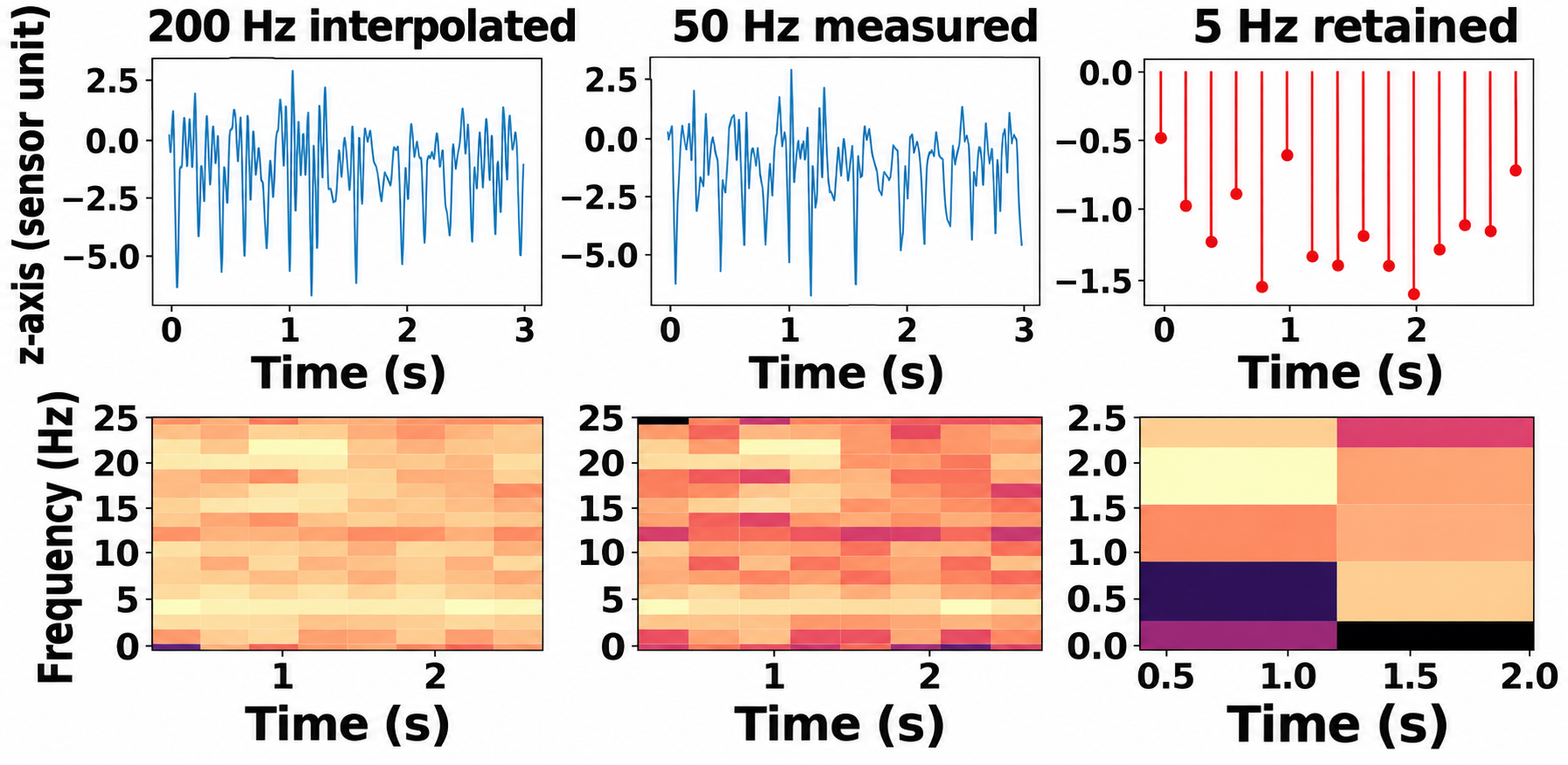}
  \vspace{-0.5em}
  \caption{{\color{black}5 Hz retains the segment's coarse level, direction changes, and low-frequency energy pattern.}}
  \label{fig:waveform}
   \vspace{-0.8em}
\end{figure}

\begin{figure*}[t]
  \centering
  \includegraphics[
    width=0.7\textwidth,
    trim=6 4 6 4,
    clip
  ]{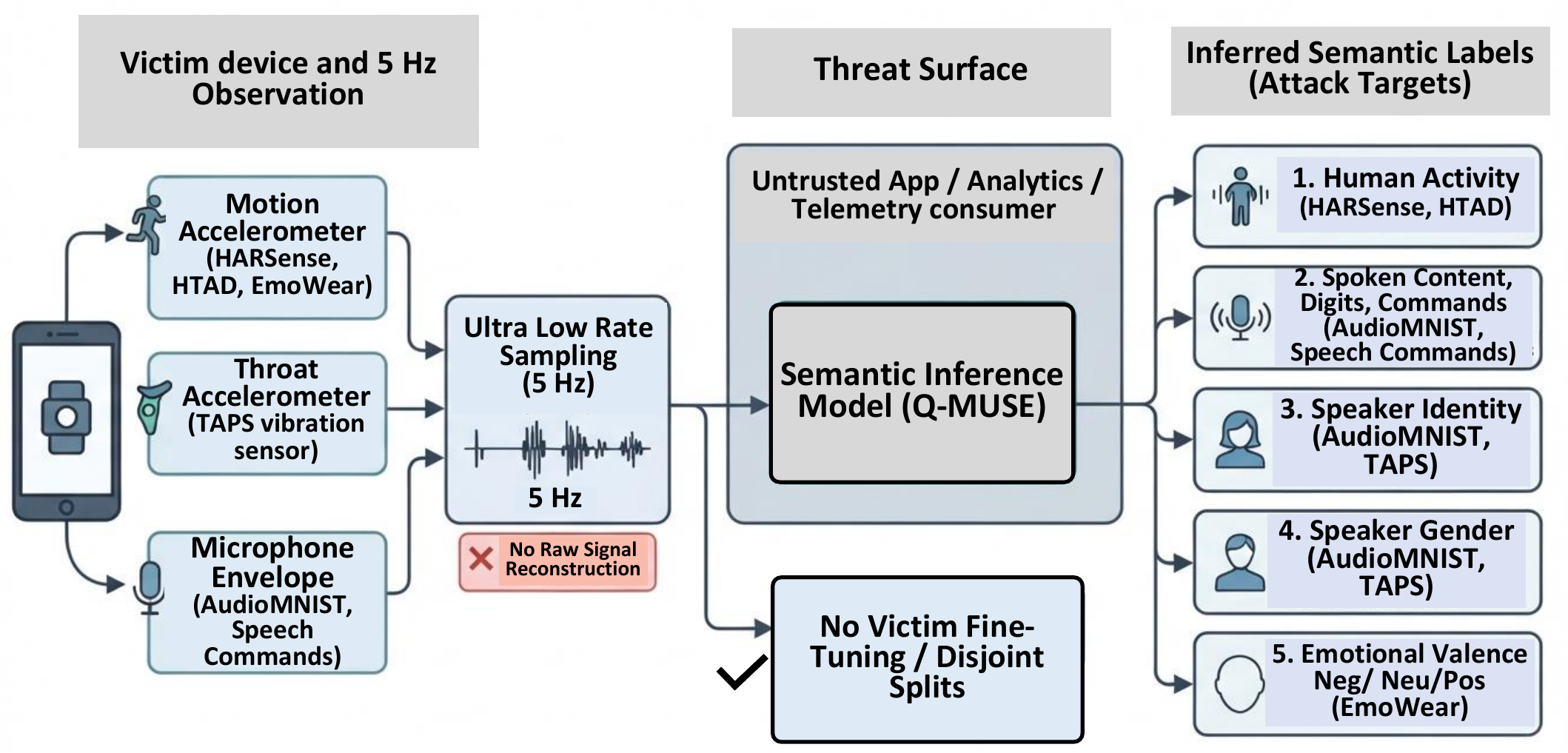}
  \vspace{-0.5em}
  \caption{Adversary, threat surface, and objective.}
  \label{fig:attackmodel}
   \vspace{-0.4em}
\end{figure*}

\section{Background and Design Motivation}
\label{sec:background}

\subsection{Sampling removes detail, not all}

Reducing accelerometer sampling rates to 5 Hz suppresses fine grained motion and speech details but may preserve low-frequency patterns. %
To motivate on the residual structures at 5~Hz that remain informative, we show a comparison at different sampling rates from accelerometer in Fig. \ref{fig:waveform} for HARSense dataset. The top row shows the same $z$-axis data of an accelerometer at three sampling rates -- 200~Hz, 50~Hz, and 5~Hz -- after anti-aliasing low pass filter. The bottom row shows their corresponding spectrograms. The 5~Hz data cannot represent energy above 2.5~Hz and do not recover the sharp excursions visible at 50~Hz and 200 Hz. It nevertheless retains the segment's coarse level, envelopes, direction changes, and low-frequency energy pattern. \emph{Therefore, the security question is whether the retained coarse structure in the segment at 5 Hz still predicts a sensitive label/class.}

\begin{table}[t]
\centering
\scriptsize
\small
\caption{Empirical ambiguity at 5\,Hz vs 20 Hz rates.}
\label{tab:ambiguity}
\setlength{\tabcolsep}{2.0pt}
\renewcommand{\arraystretch}{1.0}
\resizebox{\columnwidth}{!}{%
\begin{tabular}{lrrrr}
\toprule
Task &
$E_{\mathrm{NN}}$ at 5 Hz $\downarrow$ &
$E_{\mathrm{NN}}$ at 20 Hz $\downarrow$ &
$E_H$ at 5 Hz$\downarrow$ &
$E_H$ at 20 Hz$\downarrow$ \\
\midrule
HARSense &
27.03 & \textbf{24.32} &
20.44 & \textbf{16.59} \\

HTAD &
72.68 & \textbf{65.78} &
29.40 & \textbf{23.05} \\

AudioMNIST digit &
69.15 & \textbf{64.00} &
42.21 & \textbf{38.23} \\

AudioMNIST speaker &
64.50 & \textbf{61.90} &
41.69 & \textbf{40.26} \\

AudioMNIST gender &
40.20 & \textbf{39.50} &
57.71 & \textbf{53.48} \\

TAPS speaker &
67.50 & \textbf{63.00} &
40.97 & \textbf{38.89} \\

\bottomrule
\end{tabular}%
}
\end{table}

\subsection{Uncertainty and ambiguity at low-rate}

At an extremely low sampling rate of 5 Hz, many distinct high-rate signals exhibit nearly identical 5~Hz observations. This falls under the many-to-one mapping problem, which introduces label/class ambiguity, motivating our work to represent information-loss uncertainty. To measure the label/class ambiguity at low rates, such as at 5 Hz and 20 Hz, for the first time, we introduce two metrics: nearest-neighbor mismatch rate and neighborhood-label entropy.

\textbf{Nearest-neighbor mismatch rate:} It measures ambiguity using the labels of nearby training examples. For each test example $i$, let $y_i$ be its true label, $y_{i,(r)}$ be the label of its $rth$ nearest training neighbor, $n$ be the number of test examples, and $K$ be the number of classes. The nearest-neighbor mismatch rate, $E_{\mathrm{NN}}$, is: $E_{\mathrm{NN}}=\frac{100}{n}\sum_i
\mathbf{1}[y_i\ne y_{i,(1)}]
\label{eq:nn-mismatch}$. It is the percentage of test examples whose closest training neighbor has a different label. Higher $E_{\mathrm{NN}}$ indicates a greater local label mismatch, meaning more ambiguity and uncertainty.

\textbf{Neighborhood-label entropy:} It measures the label mixture within a larger neighborhood. We assume five nearest training neighbors around a test point, for example. Then we calculate the fraction $\widehat p_{ik}$ belonging to class $k$ in that neighborhood. Next, we calculate their normalized label entropy as
$
E_H=\frac{100}{n}\sum_i
\frac{-\sum_k\widehat p_{ik}\log\widehat p_{ik}}{\log K}
\label{eq:neighbor-entropy}
$. A low $E_H$ means that the five neighbors usually have the same label (i.e., lower ambiguity), whereas a high $E_H$ means that several class labels occur in the local neighborhood~\cite{cover2006elements} (i.e., higher ambiguity).

For 5 Hz and 20 Hz sampling rates, Table~\ref{tab:ambiguity} shows activity label ambiguity using HARSense and HTAD datatsets, and digit, speaker and gender ambiguity using AudioMNIST and TAPS datasets. For every rows/tasks in Table~\ref{tab:ambiguity}, $E_{\mathrm{NN}}$ and $E_H$ are higher for 5 Hz compared to 20 Hz, meaning more ambiguity at 5 Hz compared to a higher 20 Hz sample rate.

\section{Attack and Threat Model}
\subsection{Adversary, threat surface, and objective}

Fig.  \ref{fig:attackmodel} shows the threat model. We assume that an untrusted application, analytics service, or telemetry consumer can infer labels from 5~Hz motion, throat-accelerometer, or microphone-derived observations without reconstructing the original signal. The adversary performs \emph{semantic inference} of activity, spoken-content class, closed-set identity, gender label, or emotional valence from the data sampled at 5 Hz. The adversary may obtain labeled auxiliary data and train offline but cannot access held-out labels, alter fixed splits, or fine-tune on held-out victims. %
We evaluate offline inference only, making no claims about online segmentation, cross-device transfer, transcription, reconstruction, or quantum-hardware execution.

\begin{table}[t]
\centering
\scriptsize
\caption{Signal provenance and security interpretation.}
\label{tab:sensors}
\vspace{-0.9em}
\setlength{\tabcolsep}{2pt}
\renewcommand{\arraystretch}{1.05}
\begin{tabularx}{\columnwidth}{@{}p{.19\columnwidth}|X|p{.31\columnwidth}@{}}
\toprule
Dataset & Evaluated sensor/modality & Device / claim context \\
\midrule
HARSense & Tri-axial accelerometer & Smartphone; physical activity leakage \\
\hline
HTAD & Wrist tri-axial accelerometer & Microsoft Band~2; physical activity leakage \\
\hline
AudioMNIST & Microphone waveform re-collected at 5\,Hz using smartphone accelerometer & Smartphone; speaker and gender detection \\
\hline
TAPS & Throat-accelerometer reduced to 5\,Hz & Vibration sensor; speaker and gender detection \\
\hline
Speech Commands & Microphone waveform re-collected at 5\,Hz using smartphone accelerometer & Smartphone; command detection \\
\hline
EmoWear & Chest tri-axial accelerometer & BioHarness; exploratory physical sensing \\
\bottomrule
\end{tabularx}
\vspace{-0.5em}
\end{table}

\begin{table}[t]
\centering
\scriptsize
\caption{Nine evaluation tasks ($K$: classes)}
\label{tab:all-task-datasets}
\vspace{-0.9em}
\setlength{\tabcolsep}{1.8pt}
\renewcommand{\arraystretch}{1.0}

\begin{tabular}{@{}
p{.16\columnwidth}
p{.16\columnwidth}
p{.12\columnwidth}
>{\centering\arraybackslash}p{.045\columnwidth}
>{\centering\arraybackslash}p{.075\columnwidth}
>{\raggedleft\arraybackslash}p{.09\columnwidth}
>{\centering\arraybackslash}p{.21\columnwidth}
@{}}
\toprule
Dataset/task &
Modality &
\shortstack{Split\\disjoint} &
$K$ &
Grp. &
$N$ &
\shortstack{Train/val/\\test} \\
\midrule

HARSense &
acc. &
participant &
6 & 12 & 276 &
191/48/37 \\

\hline

HTAD &
wrist acc. &
participant &
7 & 3 & 1,098 &
352/369/377 \\

\hline

AudioMNIST digit &
audio env. &
speaker &
10 & 20 & 10,000 &
7,000/1,000/2,000 \\

\hline

AudioMNIST speaker &
audio env. &
repetition &
10 & 50 & 5,000 &
3,200/800/1,000 \\

\hline

AudioMNIST gender &
audio env. &
speaker &
2 & 10 & 5,000 &
3,000/1,000/1,000 \\

\hline

TAPS speaker &
throat-accelerometer envelope &
sentence &
10 & 100 & 1,000 &
650/150/200 \\

\hline

TAPS gender &
throat-accelerometer envelope &
speaker &
2 & 10 & 1,000 &
600/200/200 \\

\hline

Commands &
audio env. &
speaker &
6 & 1,869 & 6,000 &
4,200/900/900 \\

\hline

EmoWear &
chest acc. &
speaker &
3 & 38 & 758 &
520/116/122 \\

\bottomrule
\end{tabular}
\end{table}

\subsection{Nine evaluation scenarios/tasks}
\label{subsec:nineevaluation}

Our attack model includes extensive nine evaluations spanning activity, spoken content, speaker identity, gender, and emotional valence to assess semantic leakage at a sampling rate of 5 Hz shown in Tables~\ref{tab:sensors} and \ref{tab:all-task-datasets} with task configurations and splits. HARSense~\cite{harsense2021dataset,choudhury2021physique} and HTAD~\cite{garciaceja2021htad} use participant-disjoint activity recognition; AudioMNIST~\cite{becker2024audiomnist} and Speech Commands~\cite{warden2018commands} assess digit and limited-vocabulary recognition; TAPS \cite{kim2026taps} and AudioMNIST~ assesses speaker identity and gender classification; Emowear \cite{rahmani2024emowear} assesses negative positive and neutral valence. AudioMNIST is English and  TAPS~ is Korean datasets, demonstrating the multilingual setup. AudioMNIST and TAPS~ additionally evaluate closed-set speaker identity and gender, while EmoWear~\cite{rahmani2024emowear} evaluates three-class emotional valence %
using held-out participant trials. Exact splits appear in Appendix~\ref{app:splits}. %

Please note that AudioMNIST and Speech Commands are originally collected using microphone in their public datasets. However, we recollect these two datasets using SamsungS23+ accelerometer and speaker with $\sim$60 dB normal speaker sound pressure. HARSense, HTAD, TAPS and EmoWear are acceplerometer/smartphone collected public datasets. The use of diverse public datasets help on reproducibility and generalization of our work.

\section{Q-MUSE Methodology}
\label{sec:methodology}

Q-MUSE investigates if quantum measurements provide complementary predictive information or uncertainty descriptors beyond classical models under ambiguous 5~Hz observations. %

\subsection{Attack pipeline}

Q-MUSE follows 6 stages:
\textbf{1)} acquire and segment exposed sensor streams;
\textbf{2)} apply anti-aliasing filtering and downsample %
;
\textbf{3)} extract deterministic features %
;
\textbf{4)} perform training-only feature selection ($80\rightarrow20\rightarrow5$ for accelerometers; $518\rightarrow80\rightarrow20\rightarrow5$ for audio envelopes);
\textbf{5)} transform five standardized features using quantum measurements and combine them with the 20-feature classical route;
and \textbf{6)} predict label/class probabilities and uncertainty. %

\begin{table}[t]
\centering
\caption{$X_5$ from accelerometer
\& audio envelope paths.}
\label{tab:circuit-inputs}
\vspace{-0.85em}
\scriptsize
\setlength{\tabcolsep}{3pt}
\renewcommand{\arraystretch}{1.0}
\begin{tabularx}{\columnwidth}{@{}p{.25\columnwidth}|X@{}}
\toprule
Task & Top $X_5$ given to five qubits inputs ($q_1$--$q_5$) \\
\midrule
HARSense &
\texttt{z\_min}, \texttt{z\_jerk\_mean\_abs},
\texttt{magnitude\_range}, \texttt{z\_q25},
\texttt{magnitude\_std} \\

\hline

HTAD &
\texttt{z\_rms}, \texttt{tilt\_yz\_mean\_abs},
\texttt{z\_mean}, \texttt{y\_q75},
\texttt{tilt\_xz\_mean\_abs} \\

\hline

AudioMNIST digit &
\texttt{advanced\_105}, \texttt{advanced\_106},
\texttt{advanced\_108}, \texttt{rhythm\_12},
\texttt{advanced\_091} \\

\hline

AudioMNIST speaker &
\texttt{advanced\_151}, \texttt{advanced\_146},
\texttt{advanced\_024}, \texttt{advanced\_054},
\texttt{interp\_02} \\

\hline

AudioMNIST gender &
\texttt{advanced\_138}, \texttt{interp\_02},
\texttt{advanced\_024}, \texttt{advanced\_142},
\texttt{advanced\_139} \\

\hline
TAPS speaker &
\texttt{advanced\_008}, \texttt{rhythm\_18},
\texttt{advanced\_050}, \texttt{advanced\_049},
\texttt{advanced\_051} \\

\hline

TAPS gender &
\texttt{rhythm\_19}, \texttt{advanced\_009},
\texttt{advanced\_021}, \texttt{rhythm\_18},
\texttt{advanced\_008} \\

\hline

Speech Commands &
\texttt{interp\_09}, \texttt{advanced\_105},
\texttt{advanced\_108}, \texttt{advanced\_092},
\texttt{rhythm\_12} \\

\hline

EmoWear valence &
\texttt{tilt\_xz\_mean\_abs}, \texttt{z\_rms},
\texttt{x\_q75}, \texttt{z\_q25},
\texttt{z\_mean\_abs} \\
\bottomrule
\end{tabularx}
\end{table}

\subsection{Feature selection and extraction}
\label{subsec:Feature_funnel_construction}

Feature selection is explained by Alg \ref{alg:prepare-main}. After acquiring sensor streams and applying anti-aliasing filter, Q-MUSE uses modality-specific automatic  separate feature extraction paths for accelerometers and audio envelopes data streams. Here, HARSense, HTAD, and EmoWear provide accelerometer data streams, and AudioMNIST, TAPS, and Speech Commands provide audio envelopes data streams (see Table \ref{tab:all-task-datasets}).

\subsubsection{\textbf{Accelerometer path: $80\rightarrow20\rightarrow5$}} 
\textbf{(Row 5-10 in Algorithm \ref{alg:prepare-main}):} For HARSense, HTAD, and EmoWear, we extract 80 features: 36 axis statistics, 12 magnitude, 12 dynamics, 8 cross-axis coupling, and 12 coarse-rhythm descriptors~\cite{khan2014sensorfusion,straczkiewicz2021harreview}. Appendix~\ref{app:feature-dictionary} gives mappings for all 80 features.

 We use mutual information~\cite{cover2006elements} to rank the features. %
Fixed group quotas $(6,4,4,2,4)$ retain 20 features  ($X_{20}$) while preventing one correlated family from occupying the entire representation.  Appendix~\ref{app:selected20} gives the selected 20-feature set.

The 20 retained features ($X_{20}$)  serve two purposes: all 20 enter the manual tower and classical experts, while top five features are selected from these 20 for the quantum circuit. The manual tower, classical experts, and quantum circuit are main components of Q-MUSE explained in {\color{black} Section \ref{subsec:Q-MUSEarchitecture}.}

To choose top 5 features ($X_5$) from 20 features ($X_{20}$), we compute 5 rankings---mutual information, one-way ANOVA $F$~\cite{fisher1925statistical,pedregosa2011sklearn}, random-forest importance~\cite{breiman2001random}, L1-logistic coefficient magnitude~\cite{tibshirani1996regression}, and bootstrap stability~\cite{efron1994bootstrap}. We normalize and average the ranks, then freeze the top five ($X_5$).

\begin{algorithm}[t]
\caption{Feature selection from 5~Hz representation}
\label{alg:prepare-main}
\scriptsize
\begin{algorithmic}[1]
\STATE \textbf{Require:} Recordings $\mathcal R$, modality $d$, source rates $f_0$, group IDs $g$, labels $y$
\STATE Anti-alias and resample accelerometer signals or Hilbert envelopes to 5~Hz
\STATE non-overlapping 3-s windows $W_i$ \COMMENT{$15\times3$ acceleration; 15 audio values}
\STATE Create task-appropriate group-disjoint splits $I_{\rm tr},I_{\rm val},I_{\rm te}$
\IF{$d$ is tri-axial acceleration}
    \STATE $B\leftarrow\operatorname{PhysicalFeatures}(W)$ \COMMENT{80 features}
    \STATE $J_{20}\leftarrow\operatorname{TopByGroup}(\operatorname{MI}(B[I_{\rm tr}],y[I_{\rm tr}]);(6,4,4,2,4))$
    \STATE $X_{20}\leftarrow B[:,J_{20}]$
    \STATE Rank $X_{20}$ using training-only MI, ANOVA, RF, L1-logistic, and bootstrap stability
    \STATE Normalize and average the five rankings
\ELSE
    \STATE $B\leftarrow\operatorname{AudioEnvelopeFeatures}(W)$ \COMMENT{518 features}
    \STATE $J_{80}\leftarrow\operatorname{Top80}(\operatorname{MI}(B[I_{\rm tr}],y[I_{\rm tr}]))$
    \STATE $J_{20}\leftarrow\operatorname{Top20}(\operatorname{MI}(B[I_{\rm tr},J_{80}],y[I_{\rm tr}]))$
    \STATE $X_{20}\leftarrow B[:,J_{80}[J_{20}]]$
    \STATE Rank $X_{20}$ using training-only MI
\ENDIF
\STATE $J_5\leftarrow\operatorname{Top5}(\text{training-only ranking})$
\STATE $X_5\leftarrow X_{20}[:,J_5]$
\STATE \textbf{return} $(W,X_{20},X_5,I_{\rm tr},I_{\rm val},I_{\rm te})$
\end{algorithmic}
\end{algorithm}

\begin{figure*}[t]
  \centering
  \includegraphics[width=0.95\textwidth,height=0.4\textheight]{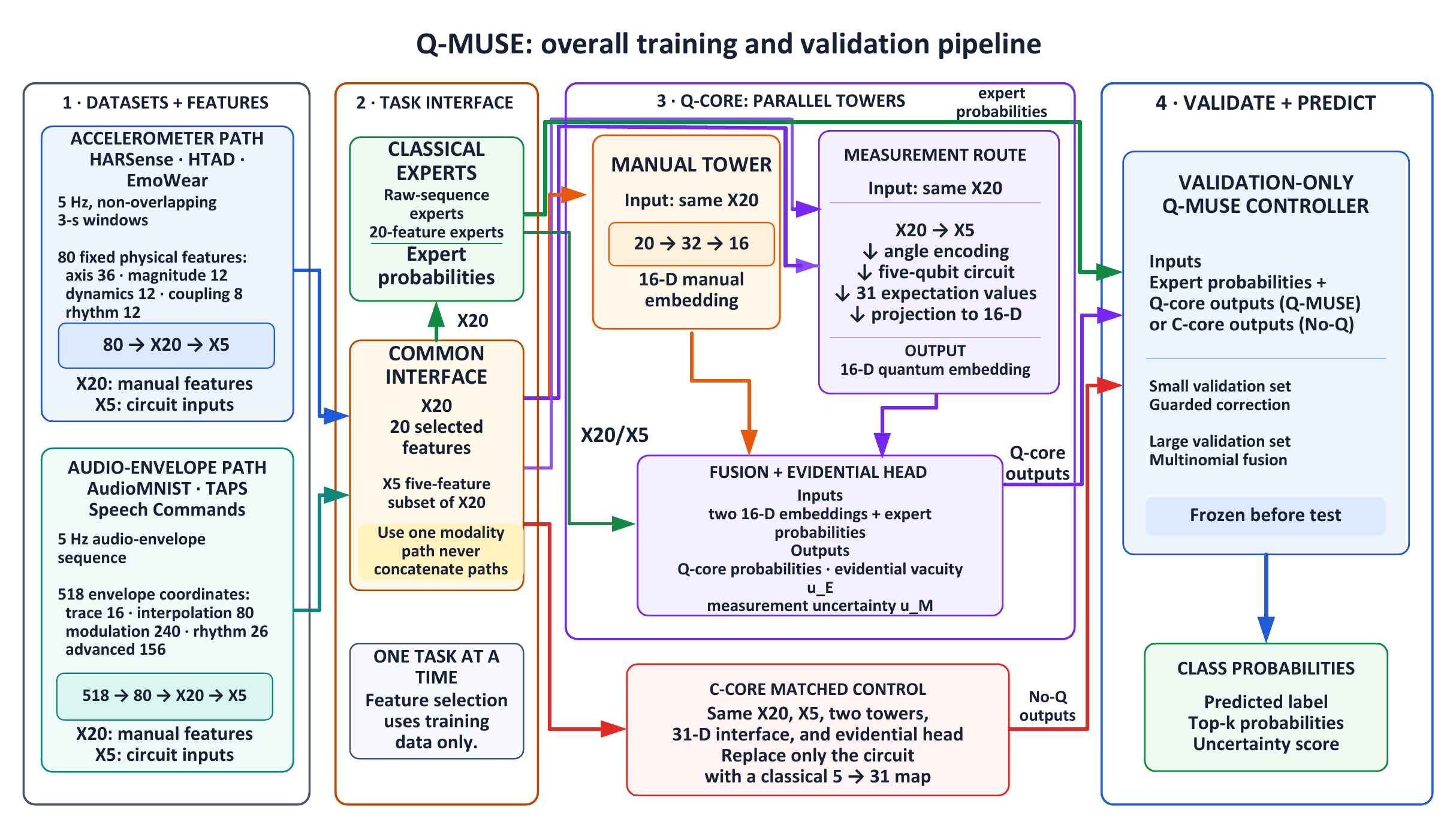}
  \vspace{-0.5em}
  \caption{Q-MUSE overall architecture; classical experts, a dual-tower Q-core, C-core, and Q-MUSE controller.}
  \Description{Block diagram of Q-MUSE showing the dataset and feature paths, classical experts, manual and measurement towers, matched C-core, validation-only controller, and class probabilities.}
  \label{fig:main-architecture}
   \vspace{-0.5em}
\end{figure*}

\subsubsection{\textbf{Audio envelope path: $518\rightarrow80\rightarrow20\rightarrow5$}} \textbf{(Row 11-16 in Algorithm \ref{alg:prepare-main}):} For AudioMNIST and Speech Commands, we compute the Hilbert amplitude envelope of acoustic waveforms. For TAPS, we apply the same operation to the 8~kHz waveform from the accelerometer-based throat-microphone channel~\cite{kim2026taps}. The envelope is resampled to 5~Hz. From this low-rate envelopes, we construct 518 features: 16 direct-trace, 80 interpolation, 240 modulation-map, 26 rhythm, and 156 advanced descriptors. We similarly use  mutual information (MI) to progressively select $518\rightarrow80\rightarrow20\rightarrow5$ features. The top 5 features are similarly denoted by $X_5$. All the $X_5$ from both accelerometer and audio envelope paths are shown in Table~\ref{tab:circuit-inputs}. These  top-5 features $X_5$ are given as input to 5 qubits to the quantum circuits explained in {\color{black} Section \ref{subsec:fiveinputquantumcircuit}.}. %

\subsection{Q-MUSE  architecture}
\label{subsec:Q-MUSEarchitecture}

Figure~\ref{fig:main-architecture} shows overall architecture into four parts: modality-specific feature selection, classical experts, the dual-tower Q core, C core, and %
Q-Muse controller. The feature selection is already explained in Section \ref{subsec:Feature_funnel_construction}.
We describe the other components of Q-MUSE below.

\subsubsection{\textbf{Classical experts}}
\label{subsubsec:classicalexpert}

\textcolor{black}{The classical experts are stand-alone non-quantum classifiers and include both non-neural and neural models.} Logistic regression, random forest (RF), XGBoost, and a multilayer perceptron (MLP) operate on the 20-feature set $X_{20}$, whereas convolutional, recurrent, and transformer experts operate directly on the raw 5-Hz sequence. \emph{The structure of the classical experts is given in Section \ref{subsec:protocols}.} Their selection protocol is given in Appendix~\ref{app:training-protocol}.

The classical experts provide expert opinion to a Q-MUSE controller explained in Section \ref{subsubsec:qmusecontroller}. The Q-MUSE controller provides a guarded correction on the outcome of the classical experts using Quantum core, which is explained below.

\subsubsection{\textbf{Quantum Core (Q-core)}}
\label{subsubsec:DualtowerQcore}

Q-core is a dual-tower model that fuses final representation of $X_{20}$ from a manual tower with the quantum circuit-derived representation of $X_5$ from a measurement tower. We explain both towers %
below.

\textbf{Manual tower:} The \emph{manual tower} is not a stand-alone classifier. It is a fully connected feed-forward MLP branch within Q-core, shown in Fig. ~\ref{fig:main-architecture}. This branch maps the 20 features $X_{20}$ through a $20\rightarrow32\rightarrow16$ multilayer perceptron to produce a 16-dimensional latent representation that is subsequently fused with the measurement-tower representation.

\textcolor{black}{\textbf{Measurement route -- Five-qubit
quantum circuits and  Measurement tower:}
The 5 features in $X_5$  are normalized and angle-encoded by %
the five-qubit, two-layer quantum circuit defined in Section \ref{subsec:fiveinputquantumcircuit}. The five-qubit quantum circuit transforms $X_5$ into 31 measurement coordinates. The \emph{measurement tower} is a fully connected feed-forward neural branch that maps these coordinates through a $31\rightarrow16$ layer to produce a 16-dimensional measurement representation. }

\textcolor{black}{\textbf{Evidential Dirichlet head:}} Q-core fuses the 16-dimensional measurement representation from the measurement tower with the 16-dimensional output of the manual tower and passes the resulting 32-dimensional vector through a $32\rightarrow K$ evidential Dirichlet classification head~\cite{sensoy2018evidential} ($K$  = number of classes). The head produces class evidence $e_k$, from which $\alpha_k=e_k+1$, predicted class probabilities $p_k=\alpha_k/\sum_j\alpha_j$, and evidential vacuity $u_E=K/\sum_j\alpha_j$ are obtained. \emph{The evidential vacuity $u_E$  is important because it measures how much uncertainty the model has due to lack of evidence (i.e., at 5 Hz) for its classification decision.}

Side-by-side, a quantum measurement \emph{uncertainty} $u_M$ is computed directly from the quantum circuit's Born entropy. %
Section~\ref{subsec:fiveinputquantumcircuit} provides the details on measurement uncertainty $u_M$ using the five-qubit quantum circuits. %

Finally, the dual tower Q-core reports the class prediction $p$ and the combined uncertainty $(u_E+u_M)/2$. The $u_E$ and $u_M$ terms retain distinct interpretations: $u_E$ is the learned lack of class evidence, whereas $u_M$ is the uncertainty derived by quantum circuit defined in Eq.~\ref{eq:uncertainty-measurements} in Section~\ref{subsec:fiveinputquantumcircuit}. %

\subsubsection {\textbf{Five-qubit quantum circuit \& uncertainty}}
\label{subsec:fiveinputquantumcircuit}

The 5-qubit quantum circuit is located in the Q-core before the measurement tower. First, the top 5 features $X_5=(x_1,\ldots,x_5)$  is normalized as $\tilde{x}_j=(x_j-\mu_j^{\mathrm{train}})/\sigma_j^{\mathrm{train}}$, where $\mu$ is the mean and $\sigma$ is the standard deviation (SD), and is converted into a bounded rotation angle $\theta_j$:

\vspace{-0.5em}
\begin{equation}
\theta_j=\pi\tanh(\tilde{x}_j/2),\qquad j\in\{1,\ldots,5\}.
\label{eq:angles}
\end{equation}
\vspace{-1em}

Starting from five qubits $\lvert0\rangle^{\otimes5}$, each of the two data-reuploading layers ($U_1(\vect{\theta})$ \& $U_2(\vect{\theta})$) transform rotation angle $\theta_j$ to $\alpha_{\ell j}$ using learned scales $s_{\ell j}$ and biases $b_{\ell j}$ (see Eqn.  \ref{eq:circuit1}). This scaling and biasing help the quantum circuit to learn how strongly each feature should affect each data-reuploading layer. Then, for each qubit $j$, the circuit applies $R_y$ and $R_z$ rotations through two rotation axes, Y and Z. After the single-qubit rotations, the circuit applies  a ring of controlled-NOT (CNOT) gates $U^{(\ell)}_{\rm ring}$~\cite{perezsalinas2020datareuploading,nielsen2010quantum} (see Eqn.  \ref{eq:circuit2}). A CNOT flips its target qubit only when the control is $\lvert1\rangle$; here it couples neighboring encoded features. Therefore, the whole process is $\lvert\psi(\vect{\theta})\rangle$, shown in Eqn. \ref{eq:circuit3}:

\vspace{-1.3em}
\begin{align}
\alpha_{\ell j}&=s_{\ell j}\theta_j+b_{\ell j}
\label{eq:circuit1}
\end{align}
\vspace{-1.5em}

\vspace{-1em}
\begin{align}
U_\ell(\vect{\theta})&=U^{(\ell)}_{\rm ring}
\prod_{j=1}^{5}R_z(\tfrac12\alpha_{\ell j}+\phi^z_{\ell j})
R_y(\alpha_{\ell j}+\phi^y_{\ell j})
\label{eq:circuit2}
\end{align}
\vspace{-1.5em}

\vspace{-1em}
\begin{align}
\lvert\psi(\vect{\theta})\rangle&=U_2(\vect{\theta})U_1(\vect{\theta})\lvert0\rangle^{\otimes5}.
\label{eq:circuit3}
\end{align}
\vspace{-1.20em}

\emph{The CNOT-ring direction reverses between layers to reduce ordering asymmetry. Repeated rotations and entanglement enable nonlinear dependencies and cross-feature interactions, enabling better feature mixing.}

Exact state-vector $\lvert\psi(\vect{\theta})\rangle$  produces five values from each of six observable families: $\langle X_j\rangle$, $\langle Y_j\rangle$, $\langle Z_j\rangle$, $\langle X_jX_{j+1}\rangle$, $\langle Z_jZ_{j+1}\rangle$, and single-qubit mixedness. Together with normalized Born entropy, these form the 31-dimensional vector $Z_Q$. For class probability $p_z=|\langle z\mid\psi\rangle|^2$ and reduced-qubit Bloch vector $\vect r_j$ -- the mixedness $m_j$, normalized Born entropy $H_B$, and quantum measurement uncertainty $u_M$ are:

\vspace{-0.8em}
\begin{align}
m_j =\tfrac12(1-\|\vect r_j\|_2^2),\,\,
H_B &=-\frac{\sum_{z\in\{0,1\}^5}p_z\log p_z}{\log 2^5},\nonumber\\
u_M &=\tfrac12H_B+\tfrac15\sum_{j=1}^{5}m_j.
\label{eq:uncertainty-measurements}
\end{align}
\vspace{-0.5em}

Here, $H_B$ measures basis-probability spread. $H_B$ is high when predicted class probability is diffused across basis states. The $m_j$ reflects qubit correlations~\cite{nielsen2010quantum}. The $m_j$ is high when qubit $j$ is strongly coupled with each other. \emph{Thus $u_M$ captures input-dependent measurement spread or uncertainty that exist in 5-Hz sensor stream.}  This uncertainty $u_M$ is different than the evidential vacuity $u_E$, which measures learned lack of class evidence. Both $u_M$ and $u_E$ are supplied to evidential head already explained in Section~\ref{subsubsec:DualtowerQcore}.

\subsubsection{\textbf{Classical control (C-core)}} C-core is a parameter- and training-budget-matched classical component. It receives the same five-feature input $X_5$ as Q-core and preserves the $20\rightarrow32\rightarrow16$ manual tower, the $31\rightarrow16$ measurement tower, the $32\rightarrow32\rightarrow K$ evidential head, the loss function, optimizer, stopping rule, and total trainable parameter count. It replaces only the 5-qubit quantum circuit with a 40-parameter classical network: a learned $5\times5$ affine transformation (25 weights and five biases), followed by five learned scales and five output biases. Fixed sine, cosine, square, neighboring-product, and binary-entropy transformations expand the resulting five latent values into the same 31-dimensional interface used by the measurement tower. C-core and Q-core work together inside of \emph{Q-MUSE controller} to provide the best class prediction from the 5-Hz sensor stream. The Q-MUSE controller is explained below.

\subsubsection{\textbf{Q-MUSE controller}}
\label{subsubsec:qmusecontroller}

The Q-MUSE controller operates outside Q-core and C-core, and does not extract features, or refit either core. It receives frozen validation-set predicted class probabilities from the model components (i.e., classical experts, Q-core, and C-core) together with their uncertainty descriptors $u_E$ and $u_M$, and learns whether a classical prediction should be retained or corrected over quantum prediction under uncertainty from the 5-Hz sensor streams. 

The strategy in Q-MUSE controller depends on the number of validation examples $n_v$. When the validation set contains fewer than 100 samples ($n_v<100$), the controller anchors on the \textit{classical expert} with the highest validation accuracy and may select one \emph{guarded correction}, which is defined below.

\textbf{Guarded correction:} Let $p_{m,i}$ be the predicted class probability vector from component $m$ on validation example $i$, and let $\widehat y_{m,i}=\arg\max_k p_{m,i,k}$. A candidate gate is,

\vspace{-1em}
\begin{equation}
g_i=
\mathbf{1}\!\left[\widehat y_{a,i}=c_a,\,
                   \widehat y_{b,i}=c_b\right] \mathbf{1}\!\left[u_{M,i}\,\diamond\,\tau\right],
\diamond\in\{\le,>\},
\label{eq:guard-main}
\end{equation}

where $a$ is the classical expert anchor, $b$ is one secondary expert (Q-core or C-core), $(c_a,c_b)$ is a disagreement-class pair, and $\tau$ is a validation-selected uncertainty threshold. Search over $(b,c_a,c_b,\diamond,\tau)$ uses only validation predictions and labels. A correction must have support from at least two validation examples, and retaining the anchor without correction is always a candidate. At inference, $p_{b,i}$ replaces $p_{a,i}$ only if the frozen rule yields $g_i=1$.

For $n_v\ge100$, the controller turns to a standard multinomial logistic-regression model. Its inputs concatenate log-probability vectors from the frozen classical experts,  Q-core, the C-core probability vector, and the Q-core uncertainty quantities, such as {\color{black}$u_E$, $u_M$, $H_B$, and $m_1,\ldots,m_5$ (see Section~\ref{subsec:fiveinputquantumcircuit}).} %
In both regimes (i.e., $n_v\ge100$ or $n_v<100$), Q-MUSE controller fitting begins only after the classical experts and both cores have been frozen.

In summary, the guarded correction replaces the Classical expert anchor's predicted class probability with that of one secondary expert only when (i) the two experts produce a validation-selected pair of disagreeing class predictions and (ii) the measurement uncertainty lies above or below a validation-selected threshold. A candidate rule must be supported by at least two validation examples, and retaining the anchor without any correction is always considered.

\subsubsection{\textbf{An example of the Q-MUSE data flow:}} %
For better understanding, we explain the Q-MUSE data flow below with HARSense example. The accelerometer path constructs 80 candidate features and selects 20 features (see Section \ref{subsec:Feature_funnel_construction}) for both the classical experts and the manual tower. From those 20, it selects top 5 features -- \texttt{z\_min}, \texttt{z\_jerk\_mean\_abs}, \texttt{magnitude\_range}, \texttt{z\_q25}, and \texttt{magnitude\_std} -- for the five qubit inputs. The quantum circuit transforms these five values into 31 measurements for the measurement tower. Suppose a classical expert, such as random forest, predicts \emph{walking} activity, Q-core predicts \emph{upstairs} activity, and Q-core reports high uncertainty. %
\textcolor{black}{If validation data show that a confident Q-core prediction reliably corrects this type of disagreement, the Q-MUSE controller switches from the random-forest prediction to the Q-core prediction; otherwise, it retains the random-forest prediction. This decision rule is frozen before test evaluation. Test labels are used only to compute the final prediction and never to select or modify the controller's prediction.}

\section{Evaluation Setup}

\subsection{Protocols, metrics, and baselines}
\label{subsec:protocols}

\textbf{Protocols:} We adopt split-safe evaluation (Algorithm~\ref{alg:prepare-main}): training data to determine feature selection and fit classical experts, Q-core, and C-core; validation selects checkpoints, calibrates predictions, and fits Q-MUSE controllers. All components are frozen before testing (Appendix~\ref{app:training-protocol}). Primary results use seed 42. We also do ten-seed experiments by varying initialization, minibatch order, and controller randomness while keeping splits, features, and classical predictions fixed. Q-core and C-core have matched capacities ($2{,}968+33K$ parameters). %
All details appear in Table~\ref{tab:config-main} and Appendix~\ref{app:added-evidence}. 

\textbf{Metrics:} We use top-1/top-$k$ accuracy, macro-F1, negative log-likelihood (NLL), expected calibration error (ECE)~\cite{guo2017calibration}, uncertainty-based error-detection AUROC and average precision (AP)~\cite{fawcett2006roc,saito2015precisionrecall}, and risk--coverage behavior. %
Top-1 accuracy, macro-F1, top-$k$ accuracy, AUROC, and AP are higher-is-better ($\uparrow$); NLL and ECE %
are lower-is-better ($\downarrow$). %

We use an AMD Ryzen~9~7950X3D (16 cores, 32 threads), 95.1~GiB RAM, Python~3.11.17, PyTorch~2.5.1 (CUDA~12.4), scikit-learn~1.5.2, and XGBoost~3.2.0. Inference ran %
using FP32 neural computations and complex64 statevector simulation.

\textbf{Baseline:} We use 4 models that we have in Classical experts (see Section \ref{subsubsec:classicalexpert}) as baselines. They are Random Forest (RF), logistic regression (LR), convolution network (CNN), and multilayer perceptron (MLP). All baselines use the same 20 features ($X_{20}$) as inputs and has the same model structure as Classical experts in Q-MUSE. The CNN has 2 convolution layers with (3,32) and (32,64) input-output channels with kernel size 3. The MLP has 2 hidden layers with 64 and 32 neurons. The RF uses 500 decision trees.

\begin{table}[t]
\centering
\caption{Physical activity and valence classification.}
\label{tab:performance-physical}
\vspace{-0.9em}
\resizebox{\columnwidth}{!}{%
\begin{tabular}{lrrrrr}
\toprule
Task & RF $\uparrow$ & CNN $\uparrow$ & LR $\uparrow$ & MLP $\uparrow$ & Q-MUSE $\uparrow$ \\
\midrule
HARSense & 91.89 & 45.95 & 81.08 & 72.97 & \textbf{97.30} \\
HTAD & 33.42 & 48.81 & 38.73 & 32.96 & \textbf{60.48} \\
EmoWear valence & 47.54 & 46.61 & 46.72 & 46.71 & \textbf{48.36} \\
\bottomrule
\end{tabular}%
}
\vspace{-0.5em}
\end{table}

\begin{table}[t]
\centering
\caption{Spoken-content classification.}
\label{tab:performance-content}
\vspace{-0.9em}
\resizebox{\columnwidth}{!}{%
\begin{tabular}{lrrrrr}
\toprule
Task & RF $\uparrow$ & CNN $\uparrow$ & LR $\uparrow$ & MLP $\uparrow$ & Q-MUSE $\uparrow$ \\
\midrule
AudioMNIST digit & 47.15 & 43.80 & 38.80 & 45.55 & \textbf{47.20} \\
Speech Commands & 44.78 & 46.11 & 43.22 & 45.67 & \textbf{46.33} \\
\bottomrule
\end{tabular}%
}
\vspace{-0.5em}
\end{table}

\begin{table}[t]
\centering
\caption{Speaker and gender classification.}
\label{tab:performance-identity}
\vspace{-0.9em}
\resizebox{\columnwidth}{!}{%
\begin{tabular}{lrrrrr}
\toprule
Task & RF $\uparrow$ & CNN $\uparrow$ & LR $\uparrow$ & MLP $\uparrow$ & Q-MUSE $\uparrow$ \\
\midrule
AudioMNIST spk. & 40.81 & 35.50 & 30.01 & 36.70 & \textbf{41.90} \\
AudioMNIST gen. & 64.71 & 64.20 & 63.10 & 63.50 & \textbf{65.90} \\
TAPS spk. & 45.12 & 47.50 & 42.50 & 46.51 & \textbf{47.50} \\
TAPS gen. & 50.07 & 32.00 & 72.09 & 60.12 & \textbf{85.50} \\
\bottomrule
\end{tabular}%
}
\vspace{-0.5em}
\end{table}

\begin{table}[t]
\centering
\caption{Activity classification for different custom classical models. Here, CNN + BiGRU + BiLSTM = CNNBB}
\label{tab:performance-physical_extra}
\vspace{-0.9em}
\resizebox{\columnwidth}{!}{%
\begin{tabular}{lrrrrr}
\toprule
Task & XGBoost $\uparrow$ & PMLP $\uparrow$ & CNNBB $\uparrow$ & Transformer $\uparrow$ & Q-MUSE $\uparrow$ \\
\midrule
HARSense & 89.19 & 45.95 & 40.54 & 62.16 & \textbf{94.59} \\
HTAD & 31.03 & 32.11 & 36.34 & 35.28 & \textbf{56.53} \\

\bottomrule
\end{tabular}%
}
\vspace{-0.5em}
\end{table}

\section{Results and Analysis}

\subsection{Semantic inference at 5~Hz}

Tables \ref{tab:performance-physical}--\ref{tab:performance-identity} show the nine evaluation scenarios/tasks (see Section \ref{subsec:nineevaluation}) and compare Q-MUSE with all 4 classical baselines using the top-1 accuracy (\%).

\textbf{Physical activity and valence:}
Q-MUSE leads 97.30\% on HARSense, 60.48\% on HTAD , and 48.36\% on EmoWear. %

\textbf{Spoken content:}
Q-MUSE leads on AudioMNIST digits (47.20\%) and Speech Commands (46.33\%). %

\textbf{Speaker and gender:}
 Q-MUSE leads on AudioMNIST speaker/gender (41.90\%/65.90\%), and TAPS speaker (47.50\%) and TAPS gender (85.50\%).

Therefore, Q-MUSE outperforms the classical models in all scenarios. Please note that we use the same classical models from the Classical experts for comparisons and Q-MUSE outperforms them. \emph{This indicates that the uncertainty feedback from the Q-core to the Q-MUSE controller provides enough inductive bias  to the classical experts for guarded correction.}

This also indicates that if we design our own custom classical models and use them in the Classical experts in Q-MUSE methodology, our Q-MUSE may outperform them. To claim this in Table \ref{tab:performance-physical_extra}, we use XGBoost, Physics-regularized MLP (PMLP), CNN + BiGRU + BiLSTM, and Transformer as baselines and use them in Classical experts. Table \ref{tab:performance-physical_extra} indicates that our Q-MUSE also outperform all the classical models that are present in the Classical experts as well.

The PMLP has same 2 hidden layers like MLP with six physics- or kinematics-related auxiliary targets. The CNN + BiGRU + BiLSTM has 2 convolutional layers, one bidirectional GRU, and one bidirectional LSTM. The Transformer has linear input embedding, learned positional embedding, two Transformer encoder layers, four attention heads per encoder layer, feed-forward dimension of 64, mean pooling , and final linear classification layer.

\vspace{-0em}
\subsection{Performance at other sampling rates}

Table \ref{tab:native-rate} shows LOPO (Leave-One-Person-Out) activity inference at different sample rates for Q-MUSE on HARSense and HTAD datasets within 1 Hz to 20 Hz. %
Table~\ref{tab:native-rate} shows substantial 5~Hz accuracy (83.39\% / 59.89\%), increasing to 91.92\% / 60.29\% at 20~Hz. Even 1~Hz retains discriminative information, although improvements are not strictly monotonic. \emph{Importantly, these results at different sampling frequencies establish the low-rate leakage phenomenon independent of datasets and show that an attacker can recover
substantial activity semantics from 1-20 Hz physical accelerometer data.}

\begin{table}[t]
\centering
\small
\caption{LOPO activity inference at diff. sampling rates.} %
\label{tab:native-rate}
\vspace{-0.5em}
\setlength{\tabcolsep}{3pt}
\begin{tabular}{lrrrrr}
\toprule
Dataset & 1 Hz $\uparrow$ & 2 Hz $\uparrow$ & 5 Hz $\uparrow$ & 10 Hz $\uparrow$ & 20 Hz $\uparrow$  \\
\midrule
HARSense & 75.55 & 77.47 & 83.39 & 85.91 & \textbf{91.92} \\
HTAD & 55.78 & 56.27 & 59.89 & 59.06 & \textbf{60.29}  \\
\bottomrule
\end{tabular}
\vspace{-0.5em}
\end{table}

\begin{table}[t]
\vspace{-0em}
\centering
\small
\caption{Ten-seed training stability. Cells report test top-1 accuracy mean$\pm$sample SD (\%, $\uparrow$)}%
\label{tab:seed-stability_}
\vspace{-0.5em}

\setlength{\tabcolsep}{3pt}
\begin{tabular}{lrrrr}
\toprule
Task & RF & CNN & LR & Q-MUSE \\
\midrule
HARSense & 91.89$\pm$1.28 & 45.95$\pm$3.17 & 81.08$\pm$2.79 & \textbf{97.30$\pm$0.03} \\
HTAD & 32.42$\pm$3.21 & 48.81$\pm$2.98 & 38.73$\pm$3.22 & \textbf{60.48$\pm$1.32} \\
\bottomrule
\end{tabular}
\vspace{-0.5em}
\end{table}

\begin{table}[t]
\centering
\small
\caption{Comparison with Watch the Rhythm.} %
\label{tab:comparisonwatchtherhthym}
\vspace{-0.5em}
\setlength{\tabcolsep}{3pt}
\begin{tabular}{lrrr}
\toprule
Model & 5 Hz $\uparrow$ & 50 Hz $\uparrow$ & 200 Hz $\uparrow$  \\
\midrule
Watch the Rhythm  & 34.19 & 57.91 & 78.92 \\
Q-MUSE &  47.20 & 71.06 & 85.29  \\
\bottomrule
\end{tabular}
\vspace{-0.5em}
\end{table}

\begin{figure*}[t]
  \centering
  \includegraphics[
    width=\textwidth,
    trim=6 5 6 5,
    clip
  ]{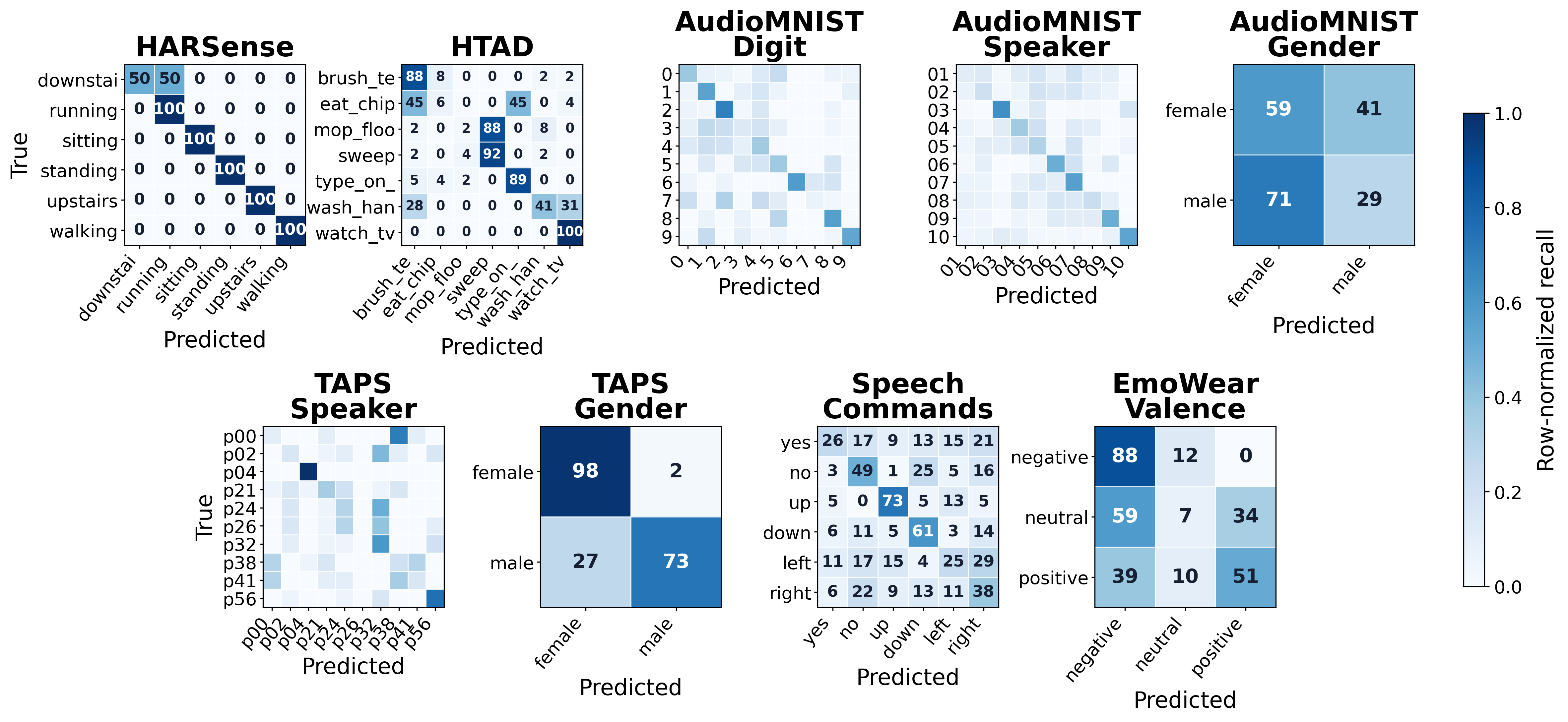}
  \caption{Class-specific prediction performance across the nine evaluation tasks.}
  \Description{Grid of row-normalized confusion matrices for HARSense, HTAD, AudioMNIST, TAPS, Speech Commands, and EmoWear.}
  \label{fig:confusions}
\end{figure*}

\begin{table*}[t]
\centering
\small
\caption{Full-\system probabilistic metrics across nine evaluation scenarios. Top-$k$ values are descriptive when $k\geq K$; metrics are not directly comparable as task rankings.}
\label{tab:probabilistic}
\vspace{-0.5em}
\begin{tabular}{@{}lrrrrrrrrr@{}}
\toprule
Task & $n$ & Top-1 $\uparrow$ & Top-3 $\uparrow$ & Top-5 $\uparrow$ & F1 $\uparrow$ & NLL $\downarrow$ & ECE $\downarrow$ & Err.-AUROC $\uparrow$ & Err.-AP $\uparrow$ \\
\midrule
HARSense &
37 & \best{97.30} & \best{100.00} & \best{100.00} &
\best{93.57} & \best{0.311} & 0.198 &
\best{0.917} & 0.250 \\

HTAD &
377 & 60.48 & 90.98 & \best{100.00} &
51.38 & 1.314 & 0.131 & 0.567 & 0.494 \\

AudioMNIST digit &
2,000 & 42.10 & 73.65 & 88.60 &
41.32 & 2.263 & 0.256 & 0.651 & 0.702 \\

AudioMNIST speaker &
1,000 & 39.40 & 69.00 & 87.10 &
38.78 & 1.650 & 0.074 & 0.603 & 0.670 \\

AudioMNIST gender &
1,000 & 43.90 & \best{100.00} & \best{100.00} &
42.56 & 0.839 & 0.235 & 0.519 & 0.564 \\

TAPS speaker &
200 & 36.00 & 76.50 & 94.00 &
33.09 & 1.507 & 0.092 & 0.621 & 0.714 \\

TAPS gender &
200 & 85.50 & \best{100.00} & \best{100.00} &
85.27 & 1.092 & 0.153 & 0.430 & 0.130 \\

Speech Commands &
900 & 45.33 & 79.22 & 97.11 &
44.30 & 1.376 & \best{0.033} &
0.658 & 0.690 \\

EmoWear valence &
122 & 48.36 & \best{100.00} & \best{100.00} &
42.48 & 6.458 & 0.468 &
0.708 & \best{0.740} \\
\bottomrule
\end{tabular}
\end{table*}

\subsection{Comparison with Watch the Rhythm}

We use the Pause Rhythm and Intensity Rhythm features from the Watch the Rhythm paper and do classification on AudioMNIST dataset at 5 Hz, 50 Hz, and 200 Hz sampling rates. We compare the top-1 accuracy (\%) results with our Q-MUSE in Table \ref{tab:comparisonwatchtherhthym}. Q-MUSE outperforms the Watch the Rhythm methods with a random forest classifier.

\subsection{Performance at different seeds}
\label{subsec:seevariability}

We repeat training on ten different seeds - \{7, 21, 42, 84, 168, 256, 512, 1024, 2048, 4096\} - for neural initialization, minibatch order, and Q-MUSE controller randomness on HARSense and HTAD datasets. The data partitions, selected $X_{20}/X_5$ features, and classical-expert predictions are frozen at their primary definitions. %
Table~\ref{tab:seed-stability_} shows that Q-MUSE exceeds the classical baselines in all ten runs for HARSense and  HTAD activity recognition. This experiment supports algorithmic stability on the same test cases.

\subsection{Class-specific accuracy}
\vspace{-0.0em}

Figure~\ref{fig:confusions} reports top-1 accuracy heatmaps for all nine evaluation scenarios for their individual class. HARSense is nearly diagonal, consistent with 97.30\% top-1. HTAD exhibits misclassifications in \texttt{brush\_te} -- \texttt{eat\_chip} -- \texttt{wash\_hand}. AudioMNIST and TAPS speaker classes spread errors across multiple identities. Binary gender errors are easier to inspect directly: TAPS is strongly diagonal. %
Appendix~\ref{app:classwise} complements these heatmaps with the minimum, median, and maximum per-class recall for each evaluation scenario and identifies the weakest class.

\subsection{Probabilistic quality and uncertainty}

We evaluate probability reliability and error detection independently of accuracy using NLL, ECE, AUROC, and AP (see Table~\ref{tab:probabilistic}), treating classification errors as positive scored by uncertainty. Table~\ref{tab:probabilistic} shows that high accuracy does not always guarantee improvement in calibration and uncertainty-based errors. For example, HARSense has 97.30\% top-1 accuracy and a high uncertainty-based error-AUROC (0.917), while TAPS gender has 85.50\% accuracy but a lower AUROC of 0.430. EmoWear has large NLL/ECE despite its numerical top-1 lead. %
Overall, low-rate semantic leakage persists; while circuit-input benefits, training stability, and uncertainty reliability remain task-dependent. %

\begin{table}[t]
\centering
\small
\caption{Frozen Q-MUSE-Core accuracy (\%) under feature-space Gaussian noise}
\label{tab:snr}
\vspace{-0.5em}
\setlength{\tabcolsep}{3pt}
\renewcommand{\arraystretch}{1.06}
\begin{tabular}{@{}
>{\raggedright\arraybackslash}p{0.245\columnwidth}
rrrrrr
@{}}
\toprule
Task & Clean & 20 dB & 40 dB & 60 dB & 70 dB & 80 dB \\
\midrule
HARSense
& 64.86 & 65.77 & 64.86 & 64.86 & 64.86 & 64.86 \\
\hline
HTAD
& 32.89 & 33.51 & 33.16 & 32.89 & 32.89 & 32.89 \\
\hline
AudioMNIST digit
& 47.15 & 45.87 & 47.10 & 47.05 & 47.07 & 47.10 \\
\hline
AudioMNIST speaker
& 35.50 & 28.50 & 36.20 & 35.40 & 35.50 & 35.50 \\
\hline
AudioMNIST gender
& 64.20 & 63.37 & 64.40 & 64.27 & 64.27 & 64.20 \\
\hline
TAPS speaker
& 47.50 & 47.83 & 47.67 & 47.50 & 47.50 & 47.50 \\
\hline
TAPS gender
& 32.00 & 33.00 & 32.17 & 32.00 & 32.00 & 32.00 \\
\hline
Speech Commands
& 46.11 & 43.37 & 46.19 & 46.19 & \textbf{46.19} & 46.11 \\
\hline
EmoWear valence
& 33.61 & 31.15 & 33.61 & 33.61 & 33.61 & 33.61 \\
\bottomrule
\end{tabular}
\end{table}

\begin{figure}[t]
\centering
\includegraphics[
    width=0.94\columnwidth,
    trim=6 5 6 5,
    clip
]{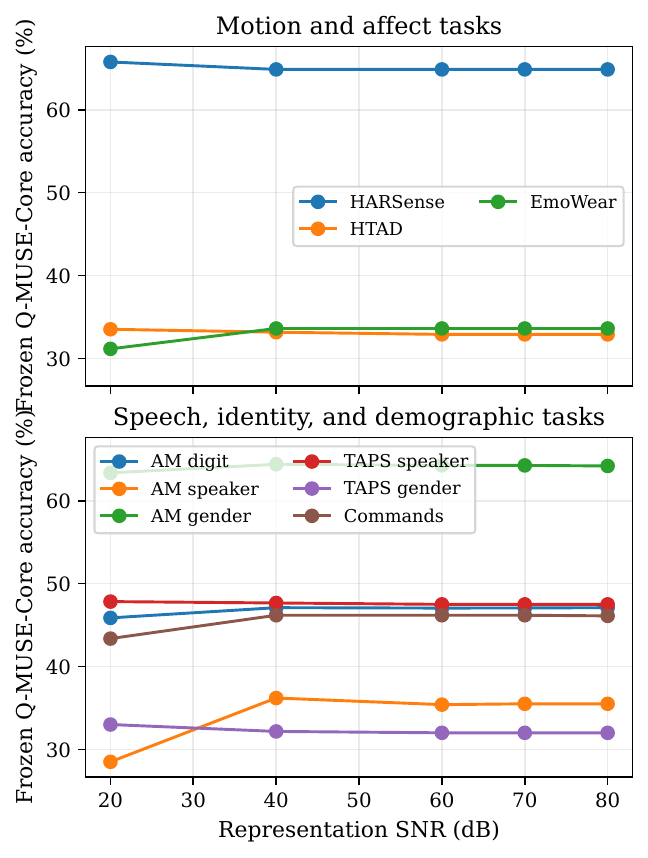}
\caption{Q-MUSE accuracy under Gaussian noise %
.}
\Description{Two line charts show frozen Q-MUSE-Core accuracy as representation signal-to-noise ratio changes for motion and affect tasks and for speech, identity, and demographic tasks.}
\label{fig:snr}
\end{figure}

\subsection{Performance at different noisy SNRs}

We evaluate frozen Q-MUSE sensitivity to representation-level Gaussian noise using $\mathrm{SNR}_{\mathrm{dB}}=10\log_{10}(\mathbb{E}[Z^2]/\mathbb{E}[N^2])$. We vary signal-to-noise ratio (SNR) from 20 dB to 80 dB using Gaussian noise. Table \ref{tab:snr} and Figure \ref{fig:snr} show that at 40--80~dB SNR, results round to the clean score for almost every scenario. At 20~dB, the largest loss occurs on AudioMNIST speaker (7.00 points), followed by Speech Commands (2.74) and EmoWear (2.46). These results show that our Q-MUSE keeps its stability within 40-80 dB SNR but it degrades slightly at high noise 20 dB SNR or below.

\begin{table}[t]
\centering
\scriptsize
\caption{Frozen Q-core circuit-input ablation. Positive ablation loss indicates that the removed feature contributed to the original prediction.}
\label{tab:qfeature-ablation}
\setlength{\tabcolsep}{5pt}
\begin{tabular}{l|r|r|l}
\toprule
Task & All five $\uparrow$ & Best single $\uparrow$ & Largest loss (feature) $\uparrow$ \\
\midrule
HARSense &
\textbf{64.86} & \textbf{64.86} &
\textbf{+2.70} (z\_jerk\_mean\_abs) \\

HTAD &
\textbf{32.89} & 28.12 &
\textbf{+5.57} (tilt\_xz\_mean\_abs) \\

AudioMNIST digit  &
\textbf{47.15} & 42.15 &
\textbf{+8.40} (advanced\_108) \\

AudioMNIST speaker &
\textbf{35.50} & 32.60 &
\textbf{+2.00} (interp\_02) \\

AudioMNIST gender &
\textbf{64.20} & 50.00 &
\textbf{+8.90} (advanced\_139) \\

TAPS speaker &
\textbf{47.50} & 29.00 &
\textbf{+19.00} (advanced\_008) \\

TAPS gender &
32.00 & \textbf{52.00} &
\textbf{+9.00} (rhythm\_19) \\

Speech Commands &
\textbf{46.11} & 41.00 &
\textbf{+6.56} (interp\_09) \\

EmoWear valence &
33.61 & \textbf{38.52} &
\textbf{+9.02} (x\_q75) \\
\bottomrule
\end{tabular}
\end{table}

\begin{figure}[t]
  \centering
  \includegraphics[
    width=0.96\columnwidth,
    trim=5 4 5 4,
    clip
  ]{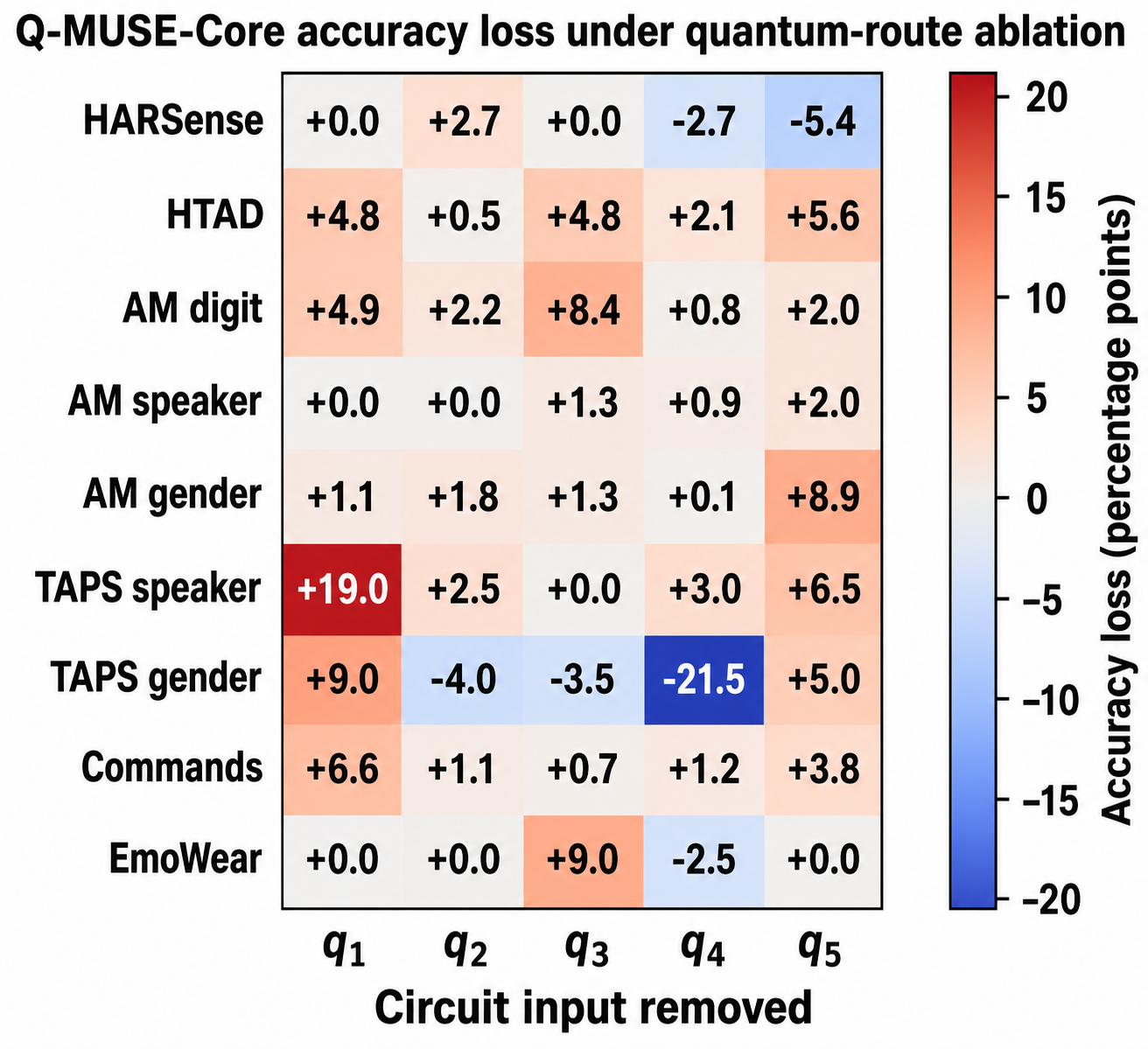}
  \caption{Frozen circuit-input ablation across tasks. Positive values indicate accuracy loss after ablation; negative values indicate accuracy improvement.}
  \Description{Heatmap of accuracy loss when each of five circuit inputs is removed for nine evaluation tasks.}
  \label{fig:feature-ablation}
\end{figure}

\subsection{Ablation on number of qubits}

We ask whether all five qubits contribute equally in the quantum circuits. %
This section should not be interpreted as evidence of hardware advantage. Table~\ref{tab:qfeature-ablation} compares the five-qubit quantum route with the best one-qubit route and reports the largest leave-one-out loss. TAPS speaker is most dependent on a single qubit feature: removing \texttt{advanced\_008} costs 19 points. AudioMNIST digit, gender, and EmoWear each have a feature whose removal costs about 8--9 points; Speech Commands loses 6.56 points without \texttt{interp\_09}; and HTAD loses 5.57 points without \texttt{tilt\_xz\_mean\_abs}. These changes show distinct functional contributions even when two raw features are correlated.
Figure~\ref{fig:feature-ablation} shows the qubit-wise improvement separately. %

\begin{table}[t]
\centering
\small
\setlength{\tabcolsep}{3pt}
\renewcommand{\arraystretch}{1.06}
\caption{Round-$N$ quantum circuit-input precision control.
Values are top-1 accuracy (\%).}
\label{tab:round-n}
\begin{tabular}{@{}>{\raggedright\arraybackslash}p{0.35\columnwidth}rrrr@{}}
\toprule
Task & Clean & Round-1 & Round-2 & Round-3 \\
\midrule
HARSense & \textbf{64.86} & \textbf{64.86} & \textbf{64.86} & \textbf{64.86} \\
HTAD & 32.89 & \textbf{33.42} & 32.89 & 32.89 \\
AudioMNIST digit & 47.15 & \textbf{47.25} & 47.05 & 47.15 \\
AudioMNIST speaker & 35.50 & \textbf{35.60} & \textbf{35.60} & 35.50 \\
AudioMNIST gender & 64.20 & 63.70 & \textbf{64.40} & 64.10 \\
TAPS speaker & \textbf{47.50} & \textbf{47.50} & \textbf{47.50} & \textbf{47.50} \\
TAPS gender & 32.00 & \textbf{32.50} & 32.00 & 32.00 \\
Speech Commands & \textbf{46.11} & \textbf{46.11} & \textbf{46.11} & \textbf{46.11} \\
EmoWear valence & \textbf{33.61} & 32.79 & \textbf{33.61} & \textbf{33.61} \\
\bottomrule
\end{tabular}
\end{table}

\begin{table}[t]
\centering
\small
\setlength{\tabcolsep}{2pt}
\renewcommand{\arraystretch}{1.06}
\caption{Random-$N$ quantum circuit-input precision control.
Values are top-1 accuracy (\%).}
\label{tab:random-n}
\begin{tabular}{@{}>{\raggedright\arraybackslash}p{0.350\columnwidth}rrrr@{}}
\toprule
Task & Clean & Random-1 & Random-2 & Random-3 \\
\midrule
HARSense & 64.86 & \textbf{67.57} & 64.86 & 64.86 \\
HTAD & 32.89 & \textbf{33.05} & 32.68 & 32.89 \\
AudioMNIST digit & \textbf{47.15} & 44.65 & 46.86 & 47.05 \\
AudioMNIST speaker & 35.50 & 28.92 & \textbf{36.02} & 35.62 \\
AudioMNIST gender & 64.20 & 59.94 & 63.52 & \textbf{64.24} \\
TAPS speaker & 47.50 & 44.60 & \textbf{47.80} & 47.50 \\
TAPS gender & 32.00 & \textbf{33.10} & 32.20 & 32.00 \\
Speech Commands & 46.11 & 43.91 & 45.82 & \textbf{46.16} \\
EmoWear valence & \textbf{33.61} & 30.66 & \textbf{33.61} & \textbf{33.61} \\
\bottomrule
\end{tabular}
\end{table}

\subsection{Rounding and randomization analysis}
We study the precision experiment on the learned quantum representation by rounding the learned quantum-route features to different decimal precisions. Table \ref{tab:round-n} shows that Round-2 (two decimal points) and Round-3 (three decimal points) show negligible accuracy changes. Even Round-1 (one decimal points) changes most tasks by less than 1 point. 

Table \ref{tab:random-n} shows that Random-2 (half-width is 0.05 standardized units) and Random-3 (half-width is 0.005 standardized units) are similarly mild. Random-1 (half-width is 0.5 standardized units) is more disruptive: AudioMNIST speaker falls from 35.50\% to 28.92\%, while several smaller tests fluctuate upward. Here the purpose is to determine if the learned quantum circuit representation depends on excessive decimal precision. Thus, Q-core generally tolerates moderate precision loss ($N\geq2$), but stronger losses affect predictions.

\begin{figure}[t]
  \centering
  \includegraphics[
    width=0.94\columnwidth,
    trim=6 5 6 5,
    clip
  ]{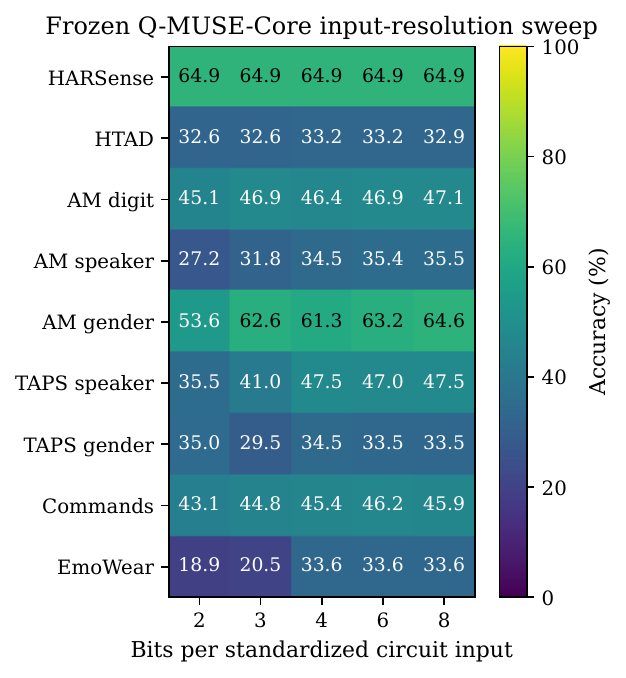}
  \vspace{-1em}
  \caption{Accuracy across the nine evaluation scenarios under 2–8-bit uniform quantization.}
  \label{fig:snrquantized}
  \vspace{-1em}
\end{figure}

\subsection{Analysis of input quantization}

We vary the input quantization from 2 to 8 bits and test the accuracy across the nine evaluation scenarios in Figure \ref{fig:snrquantized}. We evaluate whether reduced input precision suppresses semantic inference through the quantum-measurement route. Five qubit inputs are clipped to training-set 1st--99th percentile bounds and uniformly quantized to $b\in\{2,3,4,6,8\}$ bits ($2^b$ levels). Q-core remains frozen, and manual-tower inputs are unchanged, isolating circuit-input sensitivity. Figure~\ref{fig:snrquantized} show task-dependent effects. %
Higher resolution generally restores performance: TAPS speaker and EmoWear recover at 4 bits, while AudioMNIST speaker reaches 35.50\% at 8 bits. %

These findings indicate task-specific precision requirements, with coarse quantization substantially affecting some %
tasks while preserving others. %
Supplementary results appear in Appendix~\ref{app:supplementary-analysis}. %

\subsection{Classical-expert complementarity}

We examine whether classical experts provide complementary correct predictions and whether Q-MUSE's validation-trained controller exploits them. Table~\ref{tab:oracle} compares the best individual expert, uniform probability averaging, and an \emph{any-expert oracle}, which uses true test labels to select any correct classical prediction. Thus, the oracle is an unattainable upper bound for the specified expert set. %
Q-MUSE matches the HARSense oracle (97.30\%) and approaches HTAD (60.48\% vs.\ 65.78\%). On TAPS gender, Q-MUSE exceeds the classical oracle (85.50\% vs.\ 80.00\%). %
\emph{These gaps indicate that improved validation-only expert reliability estimation and selection may recover more complementary information than additional representation complexity.} %

\begin{table}[t]
\centering
\small
\caption{Classical-expert complementarity across nine tasks. Oracle uses test-label knowledge; gap is oracle minus Q-MUSE accuracy (percentage points).}
\label{tab:oracle}
\setlength{\tabcolsep}{1.45pt}
\renewcommand{\arraystretch}{1.06}
\begin{tabular}{@{}
>{\raggedright\arraybackslash}p{0.33\columnwidth}
rrrrr
@{}}
\toprule
& & \multicolumn{3}{c}{Accuracy $\uparrow$} & \\
\cmidrule(lr){2-5}
Task & Best & Uniform & Oracle & \system{} & Gap \\
\midrule
HARSense
 & 91.89 & 89.19 & 97.30 & 97.30 & +0.00 \\

HTAD
 & 48.81 & 34.48 & 65.78 & 60.48 & +5.31 \\

TAPS gender
 & 72.00 & 57.00 & 80.00 & 85.50 & -5.50 \\

Speech Commands
 & 45.78 & 45.78 & 61.44 & 45.33 & +16.11 \\

EmoWear valence
 & 47.54 & 47.54 & 55.74 & 48.36 & +7.38 \\
\bottomrule
\end{tabular}
\end{table}

\subsection{Energy and latency of Q-MUSE}
\label{sec:hardware-inference-energy}

CodeCarbon~3.3.1 monitored machine-level components at 1~s intervals (PUE=1), using Windows EMI for CPU, modeled RAM power, and GPU telemetry.  Q-MUSE achieved task-wise mean median latencies of 10.86--17.24~ms, mean p95 latencies of 13.39--20.66~ms, and gross energy estimates of 1.456--2.285~J/window.

Standalone Q-core consumes 4.28--4.63$\times$ C-core's estimated energy, distinguishing core-level cost from fusion overhead. At batch=32, throughput reaches 989--2,249 windows/s (17.09--27.59$\times$ single-window throughput), excluding batch-fill waiting. %

\section{Proposed Defense and Semantic Leakage}

Reducing the sampling rate may be useful as a defense, but the results in Table  \ref{tab:native-rate} show that it is not by itself a semantic privacy guarantee. 

A defender should combine rate limits, where possible, with explicit quantization reduction and small gaussian noise addition. Table~\ref{tab:adaptive-defense_} shows that 8-bit quantization has negligible impact, whereas 2-bit quantization reduces leakage by 13.90 and 11.53 percentage points on HARSense and HTAD, retaining 96.28\% and 78.99\% coarse-motion utility. Gaussian noise yields smaller, non-monotonic reductions (3.08--4.89 and 3.73--6.85 points, respectively). However, substantial residual leakage persists, demonstrating a task-dependent privacy--utility tradeoff rather than guaranteed protection.

These findings motivate combining source-level quantization, task-specific filtering, access controls, and restricted telemetry release, evaluated against retrained attackers. Supplementary nine-task, multi-attacker evaluations appear in Appendices~\ref{app:ninetask-defense} and~\ref{app:ninetask-utility}, with ethical rules  in Appendix~\ref{app:ethics}.

\begin{table}[t]
\centering
\scriptsize
\caption{Adaptive 5~Hz source-domain defenses under participant-wise evaluation. Leakage is detailed-activity accuracy reported as participant mean$\pm$SD; utility is mean coarse-motion accuracy (all values in \%, $\uparrow$ for both measured tasks). Every attacker is retrained under its defense.}
\label{tab:adaptive-defense_}
\setlength{\tabcolsep}{2.5pt}
\begin{tabular}{lrrrr}
\toprule
Defense & HARSense leak. & HARSense util. & HTAD leak. & HTAD util. \\
\midrule
None
& 83.39$\pm$13.99 & 100.00
& 59.89$\pm$8.69 & 85.91 \\

Quantize 8-bit
& 82.87$\pm$15.36 & 100.00
& 59.44$\pm$8.85 & 85.73 \\

Quantize 4-bit
& 77.82$\pm$13.11 & 97.10
& 57.96$\pm$7.46 & 83.00 \\

Quantize 2-bit
& 69.49$\pm$17.40 & 96.28
& 48.36$\pm$4.88 & 78.99 \\

Noise 0.05 SD
& 79.36$\pm$15.18 & 100.00
& 54.62$\pm$3.88 & 85.40 \\

Noise 0.10 SD
& 80.31$\pm$15.27 & 99.32
& 56.16$\pm$2.63 & 84.74 \\

Noise 0.25 SD
& 78.50$\pm$13.74 & 94.78
& 53.04$\pm$1.84 & 82.87 \\
\bottomrule
\end{tabular}
\end{table}

\section{Limitations}

All reported quantum circuit outputs are obtained by exact classical statevector simulation, so the paper measures neither runtime, energy, nor asymptotic quantum hardware advantage. Reproducibility and ethical boundaries appear in Appendices~\ref{app:ethics}, \ref{app:metrics-claims}, and~\ref{app:reproduction}.

\section{Conclusion}

Our findings demonstrate that 5~Hz accelerometer signals and speech-envelope probes retain sensitive semantic information despite substantial bandwidth reduction. We introduced Q-MUSE, combining manual features, simulated five-qubit measurements, and validation-trained fusion to assess semantic leakage and uncertainty. Q-MUSE achieves $97.30\%$ and $59.42\%$ mean accuracy on HARSense and HTAD, respectively. Two-bit quantization reduces activity leakage to $69.49\%$ and $48.36\%$, but residual inference persists. Quantum-derived features provide task-dependent benefits. Thus, \emph{low sampling frequency does not guarantee semantic privacy}, motivating application-specific data minimization and adaptive defense evaluation.

\bibliographystyle{ACM-Reference-Format}
\bibliography{references}

\clearpage

\appendix

\section{Supplementary Resolution and Fusion Analyses}
\label{app:supplementary-analysis}

The following frozen-model analyses support the compact summaries in the main paper. They are separated from the primary results because they diagnose representation sensitivity and fusion headroom rather than establishing the central low-rate leakage claim.

\subsection{Resolution of the five circuit inputs}
The uniform quantization results are presented in Figure~\ref{fig:snrquantized} in the main text. The frozen precision-perturbation controls and their full numerical results are provided in Section~\ref{app:ninetask-frozen}.

\subsection{Classical-expert complementarity}
The classical-expert complementarity results are presented in Table~\ref{tab:oracle} in the main text. This label-informed oracle is an upper bound for the selected classical experts, not a deployable classifier.

\FloatBarrier

\section{Additional Nine-Task Robustness and Defense Evaluation}
\label{app:ninetask-robustness}

We distinguish previously reported frozen quantum circuit-input precision
controls from the new adaptive reviewer evaluation across all nine tasks.
The frozen controls report top-1 accuracy; the new suite reports balanced
accuracy under task-specific group-disjoint partitions and attacker retraining.
These protocols measure different quantities and should not be compared
directly. The two precision-control tables below are retained for context;
they were not recomputed in the new run.

\subsection{Frozen circuit-input precision controls}
\label{app:ninetask-frozen}
Tables~\ref{tab:random-n} and~\ref{tab:round-n} perturb the five standardized
circuit inputs while holding the trained model and manual-feature route fixed.
Round-$N$ retains $N$ decimal places. Random-1, Random-2, and Random-3 use
randomization half-widths of 0.5, 0.05, and 0.005 standardized units,
respectively. These tests measure sensitivity of a frozen representation;
they do not evaluate adaptive attackers retrained on defended source traces.
The clean values describe this frozen quantum-route evaluation, rather than
the complete Q-MUSE fusion.

Round-2 and Round-3 closely preserve clean performance across the nine tasks.
Random-1 is more disruptive: AudioMNIST speaker accuracy decreases from
35.50\% to 28.92\%, a reduction of 6.58 percentage points. Smaller
randomizations generally remain close to the clean values, although the
responses are non-monotonic. Mild perturbations therefore do not consistently
remove the information used by the frozen quantum route.

\subsection{Nine-task evaluation protocol}
\label{app:ninetask-protocol}
The additional reviewer suite evaluates HARSense, HTAD, AudioMNIST
digits/speaker/gender, TAPS speaker/gender, Speech Commands, and EmoWear
valence. HARSense and HTAD use five and three participant-disjoint outer
folds, respectively. Each of the other seven tasks retains its original
train/validation/test partition: speaker-disjoint for AudioMNIST digits and
gender, sentence-disjoint for TAPS speaker identity, repetition-disjoint for
AudioMNIST speaker identity, speaker-disjoint for TAPS gender and the official
Speech Commands partition, and trial-disjoint within one participant for
EmoWear. Thus, the study contains 15 evaluation folds/partitions, rather than
15 independent participants or repeated folds for every task.

Each of ten attackers is trained from scratch under ten defense conditions
with seeds 2027, 2028, and 2029. Results are averaged across seeds within
each evaluation partition before aggregation. Preprocessing, feature
selection, and defense calibration use training data only; validation data
control neural checkpoint selection. The run completed 4,500 attacker fits
with zero failures, producing 1,500 seed-averaged attacker--partition--defense
records and 80 auxiliary utility evaluations. Device-disjoint evaluation is
unavailable because the exports contain no device identifiers.

This suite uses 59 candidate statistics for three-channel traces and 14 for
single-channel traces. It selects up to 20 manual features and five circuit
inputs, padding the manual interface with zeros when fewer than 20 candidates
exist. These results characterize the additional reviewer pipeline, which
differs from the original 80/518-feature funnels and complete Q-MUSE fusion.
For envelope tasks, defenses act on cached 5\,Hz envelope samples before
feature extraction. The TAPS cache specifically identifies an 8\,kHz
throat-microphone source channel. Under the TAPS hardware description, this
is the z-axis signal from a MEMS accelerometer mounted on the neck; the
separate acoustic-microphone channel was not used. These results should
therefore be described as throat-accelerometer envelope evidence. EmoWear
windows were recovered from its source archive and checked against the
original cached feature bank.

\subsection{Undefended performance across nine tasks}
\label{app:ninetask-baselines}
Table~\ref{tab:reviewer-baseline-summary} reports sensitive-label balanced
accuracy without a defense. Classical attackers have the highest mean on
six tasks. The quantum map has the highest mean on TAPS speaker (46.50\%),
TAPS gender (59.00\%), and Speech Commands (46.67\%). For comparison, the
matched classical map reaches 45.17\%, 39.33\%, and 46.11\% on those tasks.
On HARSense and HTAD, the quantum map reaches 53.25\% and 46.86\%, compared
with 73.07\% for XGBoost and 52.58\% for the MLP, respectively.
These descriptive rankings indicate task-dependent behavior; they do not
establish statistical superiority or a general quantum advantage.

\begin{table*}[t]
\centering
\scriptsize
\setlength{\tabcolsep}{3pt}
\caption{Undefended sensitive-label balanced accuracy (\%).
Seeds are averaged within each partition, followed by an unweighted mean
across available outer folds. HARSense/HTAD have five/three folds; the other
tasks each have one predefined partition. Bold denotes the highest displayed
value in each row. RF: random forest; ET: Extra Trees; HGB: histogram gradient
boosting; XGB: XGBoost; No-map: no measurement map; C40/F40/P40/Q40:
40-parameter classical/Fourier/polynomial/quantum maps.}
\label{tab:reviewer-baseline-summary}
\begin{tabular}{lrrrrrrrrrr}
\toprule
Task & RF & ET & HGB & XGB & MLP & No-map & C40 & F40 & P40 & Q40 \\
\midrule
HARSense & 67.70 & 69.30 & 72.32 & \textbf{73.07} & 47.94 & 61.67 & 57.85 & 58.88 & 52.48 & 53.25 \\
HTAD & 48.42 & 48.87 & 50.37 & 48.69 & \textbf{52.58} & 47.49 & 47.48 & 46.24 & 47.04 & 46.86 \\
AudioMNIST digits & 45.58 & 45.67 & 45.00 & 46.05 & \textbf{51.38} & 49.18 & 48.65 & 50.13 & 50.25 & 49.77 \\
AudioMNIST speaker & \textbf{45.23} & 44.70 & 42.40 & 43.03 & 40.30 & 37.53 & 38.43 & 37.00 & 38.00 & 36.90 \\
AudioMNIST gender & \textbf{66.27} & 66.20 & 64.00 & 65.50 & 64.43 & 63.37 & 62.63 & 61.97 & 63.73 & 62.60 \\
TAPS speaker & 42.17 & 43.33 & 42.00 & 40.17 & 43.17 & 45.67 & 45.17 & 45.50 & 45.83 & \textbf{46.50} \\
TAPS gender & 45.00 & 44.83 & 47.00 & 46.33 & 50.50 & 41.33 & 39.33 & 39.00 & 55.50 & \textbf{59.00} \\
Speech Commands & 43.15 & 43.70 & 40.67 & 42.89 & 46.26 & 46.19 & 46.11 & 46.26 & 45.85 & \textbf{46.67} \\
EmoWear valence & 47.52 & \textbf{48.35} & 46.71 & \textbf{48.35} & 45.28 & 33.33 & 33.33 & 33.33 & 35.56 & 27.64 \\
\bottomrule
\end{tabular}
\end{table*}

Seven tasks have only one predefined evaluation partition. Their three
training seeds measure variation in model training on fixed data and are
not independent participant replications. We therefore do not report
fold-level confidence intervals for these tasks.

\subsection{Adaptive defenses across all tasks}
\label{app:ninetask-defense}
Table~\ref{tab:reviewer-defense-summary} reports a descriptive attacker
envelope: the highest seed-averaged balanced accuracy among the ten attackers
is selected separately on each evaluation partition, and these maxima are
then averaged across available folds. Because the maximizing attacker can
differ across folds, this statistic can exceed the highest model mean in
Table~\ref{tab:reviewer-baseline-summary}. It is a test-set summary of the
evaluated attackers, rather than a validation-selected deployment policy.

One-bit quantization reduces the measured attacker envelope on all nine
tasks. AudioMNIST digit accuracy falls from 51.38\% to 10.60\%, AudioMNIST
speaker accuracy from 45.23\% to 11.60\%, and Speech Commands accuracy from
46.67\% to 18.44\%. The corresponding class-balanced chance references are
10\%, 10\%, and 16.67\%, respectively; numerical proximity to chance is not
a statistical equivalence result. Residual leakage remains higher on other
tasks, including TAPS speaker (23.33\% versus a 10\% chance reference) and
HARSense (51.35\% versus 16.67\%).

The response is not monotonic in bit depth or noise strength. For example,
AudioMNIST digit attack accuracy is 17.20\% with three-bit quantization but
26.63\% with two-bit quantization, while TAPS gender accuracy increases from
59.00\% without a defense to 60.67\% with three-bit quantization. Gaussian
noise at $\sigma=0.10$ increases HTAD attack accuracy from 53.22\% to 55.72\%
and TAPS speaker accuracy from 46.50\% to 49.00\%. Thus, neither modest
precision reduction nor added noise guarantees lower measured leakage after
attacker retraining.

\begin{table*}[t]
\centering
\scriptsize
\setlength{\tabcolsep}{3pt}
\caption{Adaptive attacker envelope, expressed as balanced
accuracy (\%); lower values indicate less measured sensitive-label leakage.
Quantization bounds and Gaussian scales are fitted on training data only.
G$_s$ denotes Gaussian noise at $s$ times the per-axis training standard
deviation; 2+G denotes two-bit quantization plus G$_{0.10}$.
The maximum across attackers is taken within each partition after seed
averaging. All attackers are retrained under each defense.}
\label{tab:reviewer-defense-summary}
\begin{tabular}{lrrrrrrrrrr}
\toprule
Task & None & 8-bit & 4-bit & 3-bit & 2-bit & 1-bit
& G$_{0.05}$ & G$_{0.10}$ & G$_{0.25}$ & 2+G \\
\midrule
HARSense & 75.75 & 77.26 & 74.78 & 72.19 & 53.15 & 51.35 & 75.51 & 74.24 & 66.24 & 52.94 \\
HTAD & 53.22 & 54.72 & 55.81 & 53.83 & 48.50 & 48.83 & 54.78 & 55.72 & 50.03 & 49.28 \\
AudioMNIST digits & 51.38 & 48.92 & 33.12 & 17.20 & 26.63 & 10.60 & 48.35 & 44.40 & 33.97 & 27.17 \\
AudioMNIST speaker & 45.23 & 38.63 & 26.70 & 19.23 & 23.77 & 11.60 & 37.00 & 31.77 & 23.67 & 23.87 \\
AudioMNIST gender & 66.27 & 65.53 & 62.77 & 63.50 & 60.60 & 52.70 & 64.50 & 64.10 & 62.33 & 59.70 \\
TAPS speaker & 46.50 & 46.17 & 45.17 & 42.17 & 30.83 & 23.33 & 47.33 & 49.00 & 43.17 & 29.83 \\
TAPS gender & 59.00 & 58.33 & 60.50 & 60.67 & 53.17 & 52.33 & 57.17 & 58.33 & 58.83 & 55.67 \\
Speech Commands & 46.67 & 46.04 & 36.26 & 28.44 & 30.89 & 18.44 & 43.93 & 39.85 & 33.63 & 30.93 \\
EmoWear valence & 48.35 & 49.44 & 49.17 & 49.75 & 39.04 & 37.41 & 48.06 & 49.19 & 49.15 & 34.63 \\
\bottomrule
\end{tabular}
\end{table*}

\subsection{Available privacy--utility evidence}
\label{app:ninetask-utility}
Separate auxiliary utility labels are available only for HARSense and HTAD.
Table~\ref{tab:reviewer-utility-summary} reports the retrained classifier's
coarse-motion balanced accuracy. On HARSense, one-bit quantization reduces
the attacker envelope from 75.75\% to 51.35\% while retaining 91.18\% utility
accuracy. Two-bit quantization plus Gaussian noise at $\sigma=0.10$ gives
52.94\% attack accuracy with 93.61\% utility accuracy. On HTAD, two-bit
quantization gives 48.50\% attack accuracy and 82.05\% utility accuracy,
compared with 53.22\% and 83.84\% without a defense.

No auxiliary utility target was invented for the other seven tasks.
Their attack reductions therefore do not establish a privacy--utility
trade-off or preservation of legitimate functionality. Even on HARSense and
HTAD, coarse-motion classification is a restricted proxy rather than a
guarantee of utility for arbitrary sensor applications.

\begin{table}[t]
\centering
\scriptsize
\setlength{\tabcolsep}{4pt}
\caption{Coarse-motion utility balanced accuracy (\%) after
retraining under each defense. Values are means across five HARSense and
three HTAD outer folds. Corresponding attack values appear in
Table~\ref{tab:reviewer-defense-summary}.}
\label{tab:reviewer-utility-summary}
\begin{tabular}{lrr}
\toprule
Defense & HARSense & HTAD \\
\midrule
None & 100.00 & 83.84 \\
8-bit & 100.00 & 83.95 \\
4-bit & 95.53 & 83.87 \\
3-bit & 95.59 & 78.20 \\
2-bit & 89.40 & 82.05 \\
1-bit & 91.18 & 85.66 \\
Gaussian, $\sigma=0.05$ & 99.71 & 84.13 \\
Gaussian, $\sigma=0.10$ & 99.71 & 84.29 \\
Gaussian, $\sigma=0.25$ & 97.95 & 81.53 \\
2-bit + Gaussian, $\sigma=0.10$ & 93.61 & 82.11 \\
\bottomrule
\end{tabular}
\end{table}

\subsection{Quantum-specific comparisons and inference limits}
\label{app:ninetask-map-comparisons}
Table~\ref{tab:reviewer-quantum-summary} reproduces the run's exploratory
pooled comparisons across 150 partition--defense conditions. The quantum
map's mean differences relative to the matched classical, Fourier, and
polynomial maps are $+0.72$, $+0.52$, and $-0.15$ percentage points,
respectively. All three reported bootstrap intervals include zero.
The quantum map trails Extra Trees by 3.95 points, random forest by
3.33 points, XGBoost by 3.12 points, and histogram gradient boosting by
2.53 points in the pooled summary. Its 1.56-point mean advantage over the
MLP has a nominal Wilcoxon $p=0.076$, despite a positive reported bootstrap
interval. We do not interpret either procedure as confirmatory inference.

\begin{table}[t]
\centering
\normalsize
\caption{Exploratory pooled quantum-versus-control
comparisons from the new nine-task run. $\Delta$ is quantum minus control
balanced accuracy in percentage points (pp). Intervals use 2,000 bootstrap
resamples of 150 paired partition--defense conditions; $p$ values are the
reported unadjusted Wilcoxon signed-rank values. These calculations do not
account for dependence across defense conditions.}
\label{tab:reviewer-quantum-summary}
\scriptsize
\setlength{\tabcolsep}{2pt}
\begin{tabular}{lrrr}
\toprule
Control & $\Delta$ (pp) & Reported 95\% interval (pp) & Nominal $p$ \\
\midrule
Classical map & $+0.72$ & $[-0.23,\;1.74]$ & $0.662$ \\
Fourier map & $+0.52$ & $[-0.33,\;1.43]$ & $0.535$ \\
Polynomial map & $-0.15$ & $[-1.10,\;0.84]$ & $0.073$ \\
No map & $+0.11$ & $[-0.74,\;0.98]$ & $0.550$ \\
Random forest & $-3.33$ & $[-4.82,\;-1.86]$ & $8.54\times10^{-5}$ \\
Extra Trees & $-3.95$ & $[-5.40,\;-2.47]$ & $4.41\times10^{-6}$ \\
Hist. grad. boost. & $-2.53$ & $[-4.07,\;-0.94]$ & $0.0052$ \\
XGBoost & $-3.12$ & $[-4.63,\;-1.61]$ & $9.30\times10^{-4}$ \\
MLP & $+1.56$ & $[0.12,\;2.93]$ & $0.076$ \\
\bottomrule
\end{tabular}
\end{table}

{\sloppy
The 150 paired conditions reuse 15 evaluation folds/partitions under ten
defenses; they are not 150 independent participant samples. The pooled summary
also weights HARSense five times and HTAD three times per defense, whereas
each other task contributes once; it is not an equal-task average. Neither
the bootstrap nor Wilcoxon calculation accounts for this repeated structure,
and the nine control comparisons are not adjusted for multiplicity. HTAD's
three participants, EmoWear's single participant, and the fixed cross-dataset
partitions further restrict generalization. All quantum maps are evaluated
by classical simulation. Consequently, the new run supports task-dependent
leakage and mitigation findings, but no general quantum-advantage,
quantum-hardware, or computational-speedup claim.
\par}

{\color{black}
\section{Exact Budgets and Added Experiments}
\label{app:added-evidence}
}

Please see Table \ref{tab:config-main} for the exact capacity and training-budget match between \core{} and its classical control.

\begin{table*}[t]
\centering
\caption{Exact capacity and training-budget match between \core{} and its classical control. $K$ is the number of classes. Primary-run epoch pairs are executed/retained-checkpoint counts in task order: HARSense, HTAD, AudioMNIST digit/speaker/gender, TAPS speaker/gender, Speech Commands, and EmoWear. Fixed standardization buffers and the validation-fitted evidence scale are not trainable parameters.}
\label{tab:config-main}
\scriptsize
\setlength{\tabcolsep}{4pt}
\renewcommand{\arraystretch}{1.06}
\begin{tabular}{@{}p{0.19\textwidth}p{0.385\textwidth}p{0.385\textwidth}@{}}
\toprule
Budget item & \core{} & Matched classical control \\
\midrule
Five-input map & Two-layer, five-qubit data-reuploading circuit: $2\times5\times(2$ rotations $+$ scale $+$ bias$)=40$ & $5\times5$ affine weights and five biases, followed by five scales and five output biases: $40$ \\
Shared classifier & $20\!\rightarrow\!32\!\rightarrow\!16$ manual tower; $31\!\rightarrow\!16$ measurement tower; $32\!\rightarrow\!32\!\rightarrow\!K$ fusion/evidence head & Identical architecture and 31-dimensional map interface \\
Shared parameters & $1{,}264$ manual $+544$ measurement $+1{,}120$ fusion $+33K$ head $=2{,}928+33K$ & Identical \\
Total trainable parameters & \multicolumn{2}{c}{$2{,}968+33K$ in both: $3{,}034$ ($K=2$), $3{,}067$ ($K=3$), $3{,}166$ ($K=6$), $3{,}199$ ($K=7$), $3{,}298$ ($K=10$)} \\
Optimizer/budget & AdamW; batch 64; lr $5\times10^{-4}$; weight decay $10^{-4}$; dropout 0.15; gradient-norm clip 1.0 & Identical \\
Objective & Expected Dirichlet cross-entropy plus KL weight 0.01, linearly annealed during epochs 1--10 & Identical \\
Epochs/early stopping & At most 45 epochs; validation-NLL patience 8; improvement tolerance $10^{-6}$ & Identical \\
Primary executed/retained epochs & 45/45, 45/44, 45/41, 45/45, 9/1, 45/45, 14/6, 45/45, 11/3 & 45/45, 45/44, 45/45, 45/44, 9/1, 45/45, 11/3, 45/44, 14/6 \\
Calibration search & $s_e=\exp(z)$, $z\in[-4,4]$; bounded scalar minimization of validation NLL & Identical interval and criterion \\
Architecture/optimizer search & None; widths, depth, optimizer, and training settings are fixed across tasks & None; same fixed settings \\
Fusion search & For $n_v<100$, one guarded correction with support $\ge2$ and thresholds from observed validation uncertainty; otherwise, three-fold stratified CV over $C\in\{.01,.03,.1,.3,1,3,10\}$ & No-Q uses the same regime, feature dimension, support rule, folds, and $C$ grid \\
Model selection & Lowest validation NLL for checkpoints/calibration; guard ties use net corrections then support; stacker uses mean CV accuracy and favors smaller $C$ on ties & Identical \\
\bottomrule
\end{tabular}
\end{table*}

\begin{table}[t]
\centering
\scriptsize
\caption{Adaptive 5~Hz source-domain defenses under participant-wise evaluation. Leakage is detailed-activity accuracy reported as participant mean$\pm$SD; utility is mean coarse-motion accuracy (all values in \%, $\uparrow$ for both measured tasks). Every 300-tree random-forest attacker is retrained under its defense. Narrative deltas use unrounded participant means.}
\label{tab:adaptive-defense}
\setlength{\tabcolsep}{2.5pt}
\begin{tabular}{lrrrr}
\toprule
Defense & HARSense leak. & HARSense util. & HTAD leak. & HTAD util. \\
\midrule
None & 83.39$\pm$13.99 & 100.00 & 59.89$\pm$8.69 & 85.91 \\
Quantize 8-bit & 82.87$\pm$15.36 & 100.00 & 59.44$\pm$8.85 & 85.73 \\
Quantize 4-bit & 77.82$\pm$13.11 & 97.10 & 57.96$\pm$7.46 & 83.00 \\
Quantize 2-bit & 69.49$\pm$17.40 & 96.28 & 48.36$\pm$4.88 & 78.99 \\
Noise 0.05 SD & 79.36$\pm$15.18 & 100.00 & 54.62$\pm$3.88 & 85.40 \\
Noise 0.10 SD & 80.31$\pm$15.27 & 99.32 & 56.16$\pm$2.63 & 84.74 \\
Noise 0.25 SD & 78.50$\pm$13.74 & 94.78 & 53.04$\pm$1.84 & 82.87 \\
\bottomrule
\end{tabular}
\end{table}

\section{Ethical Considerations}
\label{app:ethics}

This work evaluates privacy-relevant inference using public research datasets and offline processing. It does not collect new participant data, bypass operating-system permissions, deploy covert software, or interact with unwitting users. Nevertheless, the evaluated targets---activity, spoken content, closed-set identity, dataset-provided gender, and affective labels---can be sensitive. The security motivation is therefore defensive: systems should not infer privacy merely from a low sampling rate or reduced signal bandwidth.

The evaluation constrains that risk in three ways. First, physical accelerometer evidence, including the TAPS throat-accelerometer channel, is separated from acoustic microphone-derived transfer probes, and the latter are not presented as demonstrated commodity-accelerometer eavesdropping. Second, negative results and explicit claim boundaries are retained rather than optimizing the narrative around only successful attacks. Third, the mitigation discussion emphasizes data minimization, access control, source-domain filtering or quantization, local aggregation, and evaluation against adaptive attackers rather than presenting post-feature perturbation as a complete defense.

The metadata and affective tasks require additional caution. Binary gender labels are inherited from dataset metadata and do not represent the diversity or complexity of gender. The EmoWear result is a one-participant, within-person analysis and does not support population-level emotion inference. None of the identity, demographic, or affective models should be used for consequential employment, health, access-control, profiling, or identity-verification decisions.

\section{Dataset Partitions and Evaluation Units}
\label{app:splits}

This appendix records the frozen grouping units and sample counts used by the evaluation. These identifiers are fixed before feature selection or model fitting and are retained in the benchmark ledger so that leakage checks can be reproduced independently of model code.

\paragraph{Physical activity datasets:}
HARSense trains on subjects 02, 03, 04, 05, 06, 09, 11, and 12; validates on 07 and 10; and tests on 01 and 08. Its 276 non-overlapping windows contain 21 downstairs, 60 running, 75 sitting, 13 standing, 52 upstairs, and 55 walking examples. HTAD uses user1/user2/user3 for train/validation/test, respectively. Its 1,098 windows contain 140 brushing-teeth, 227 eating-chips, 144 mopping, 143 sweeping, 145 typing, 145 washing-hands, and 154 television examples.

\paragraph{Cross-domain and exploratory tasks:}
AudioMNIST digit classification uses a frozen speaker-disjoint 7,000/1,000/2,000 split over 20 cached speakers. Its ten-speaker identity task uses repetition-disjoint 3,200/800/1,000 partitions. Balanced AudioMNIST gender classification trains on speakers 12, 26, 29, 30, 31, and 36; validates on 27 and 28; and tests on 25 and 43. TAPS speaker identification holds out sentence identifiers (650/150/200 utterances), whereas TAPS gender classification trains on six speakers, validates on two, and tests on two. Speech Commands follows the official speaker-hash partitions with 700/150/150 examples per selected keyword. EmoWear assigns 26/6/6 complete stimulus trials to train/validation/test, yielding 520/116/122 windows from public sample participant 27-9VUW.

The cross-domain task caches retain every source identifier, grouping key, exclusion decision, and partition assignment. Closed-set identity tasks are therefore disjoint by repetition or sentence rather than by identity, while the remaining participant-, speaker-, hash-, or trial-grouped tasks preserve their declared separation across train, validation, and test. In particular, the 38 EmoWear groups are stimulus trials from one participant, not 38 speakers.

The selected sets vary across both datasets and prediction targets. The physical-activity and EmoWear tasks emphasize axis-specific distribution, magnitude, jerk, tilt, and energy descriptors, whereas the acoustic tasks draw primarily from advanced envelope, rhythm, interpolation, modulation, and trace features. The differences among tasks from the same corpus further motivate repeating selection within each training partition rather than transferring a fixed feature set across datasets or targets.

\section{Selected Twenty-Feature Sets}
\label{app:selected20}

The training-selected feature order for all nine tasks is given below.
Semicolons separate feature ranks 1--5, 6--10, 11--15, and 16--20.

\begingroup
\footnotesize
\raggedright
\setlength{\parindent}{0pt}

\noindent\textbf{HARSense:}\enspace\texttt{y\_max, z\_min, z\_iqr, y\_iqr, z\_q25;
y\_mean, magnitude\_range, magnitude\_std, magnitude\_iqr, magnitude\_max;
z\_jerk\_mean\_abs, z\_jerk\_rms, y\_jerk\_mean\_abs, y\_jerk\_rms, magnitude\_auc;
 tilt\_yz\_mean\_abs, energy\_slope, intensity\_crossings, peak\_interval\_mean\_seconds, event\_count.}\par

\noindent\textbf{HTAD:}\enspace\texttt{z\_rms, y\_q75, y\_max, z\_mean\_abs, x\_q25;
 z\_mean, magnitude\_std, magnitude\_iqr, magnitude\_q75, magnitude\_rms;
magnitude\_jerk\_mean\_abs, magnitude\_jerk\_rms, z\_jerk\_mean\_abs, x\_jerk\_mean\_abs, tilt\_yz\_mean\_abs;
 tilt\_xz\_mean\_abs, energy\_slope, cdp3\_second\_cumulative\_energy, pause\_run\_mean\_seconds, active\_run\_max\_seconds.}\par

\noindent\textbf{AudioMNIST digit:}\enspace\texttt{advanced\_105, advanced\_108, advanced\_106, rhythm\_12, advanced\_091;
advanced\_092, rhythm\_13, interp\_60, interp\_62, interp\_47;
interp\_69, interp\_59, interp\_68, interp\_71, interp\_41;
 interp\_35, interp\_48, trace\_10, interp\_54, interp\_56.}\par

\noindent\textbf{AudioMNIST speaker:}\enspace\texttt{advanced\_151, advanced\_146, advanced\_024, advanced\_054, interp\_02;
advanced\_141, advanced\_148, advanced\_145, advanced\_142, advanced\_023;
advanced\_022, advanced\_140, advanced\_143, advanced\_150, advanced\_053;
 advanced\_152, advanced\_025, advanced\_136, mod\_01\_15, advanced\_137.}\par

\noindent\textbf{AudioMNIST gender:}\enspace\texttt{advanced\_138, interp\_02, advanced\_024, advanced\_142, advanced\_139;
interp\_01, advanced\_143, advanced\_054, interp\_03, mod\_00\_11;
advanced\_141, advanced\_148, advanced\_144, mod\_00\_10, advanced\_009;
 rhythm\_19, advanced\_125, advanced\_062, advanced\_137, advanced\_052.}\par

\noindent\textbf{TAPS speaker:}\enspace\texttt{advanced\_008, rhythm\_18, advanced\_050, advanced\_049, advanced\_051;
advanced\_048, advanced\_047, advanced\_046, advanced\_045, advanced\_076;
advanced\_075, advanced\_043, advanced\_044, advanced\_079, advanced\_078;
 advanced\_080, advanced\_077, advanced\_074, advanced\_042, advanced\_081.}\par

\noindent\textbf{TAPS gender:}\enspace\texttt{rhythm\_19, advanced\_009, advanced\_021, rhythm\_18, advanced\_008;
advanced\_022, advanced\_073, advanced\_045, interp\_08, advanced\_051;
advanced\_050, advanced\_072, advanced\_049, advanced\_068, advanced\_047;
 advanced\_079, advanced\_046, advanced\_076, advanced\_075, advanced\_033.}\par

\noindent\textbf{Speech Commands:}\enspace\texttt{advanced\_105, advanced\_108, rhythm\_12, interp\_09, advanced\_092;
advanced\_091, rhythm\_13, advanced\_085, advanced\_106, advanced\_093;
rhythm\_14, advanced\_083, mod\_01\_05, mod\_01\_04, mod\_01\_03;
 rhythm\_16, advanced\_014, mod\_01\_09, interp\_52, interp\_10.}\par

\noindent\textbf{EmoWear valence:}\enspace\texttt{tilt\_xz\_mean\_abs, z\_rms, x\_q75, z\_q25, z\_mean\_abs;
z\_median, tilt\_yz\_mean\_abs, x\_rms, z\_mean, x\_mean;
x\_mean\_abs, tilt\_xy\_mean\_abs, x\_q25, x\_median, z\_min;
 x\_min, z\_q75, x\_max, z\_max, magnitude\_auc.}\par

\endgroup

\section{Artifact and Reproduction Map}
\label{app:reproduction}

The supplementary codebase \href{https://zenodo.org/records/22099309?preview=1&token=eyJhbGciOiJIUzUxMiJ9.eyJpZCI6IjA4ZGQwNGFjLTJlZWYtNGQ2Zi04ZDg2LWU4MDhmMzllMTE5MSIsImRhdGEiOnt9LCJyYW5kb20iOiJjMTFlOGY3NzIwYjdiODk3ZWJjMzdhYmRjZTEzM2Q4ZCJ9.LnnsYJb-vXthIyWCwJAa8UzYedb1M2-3peh61OYAPHefujXBVhzuPiu4JYoZXi4NXQeBla-yYuJ9kajG4mpZRw}{\texttt{Q-MUSE Zenodo artifact}} exposes two primary entry points. \texttt{ulf5-activity} reproduces the physical-activity workflow, while \texttt{ulf5-cross} prepares the AudioMNIST, TAPS, Speech Commands, and EmoWear tasks and runs the shared classical/Q-MUSE/control harness. The command \texttt{ulf5-activity security-study} reruns the participant-wise rate and adaptive-defense evaluation with a fold-refitted 300-tree random forest; these results are distinct from the fixed-split Q-MUSE leaderboard. The script \path{scripts/run_training_seed_stability.py} reruns the ten-seed HARSense, HTAD, and TAPS-gender analysis while freezing splits, selected features, and classical predictions. The archive includes \path{results/frozen/training_seed_stability.json}, \path{results/frozen/security_evaluation_rerun.json}, and \path{results/frozen/all_tasks_summary.json} as the compact manuscript inputs.

The preparation commands record source rate, target rate, representation size, overlap, class counts, grouping identifiers, exclusions, source recordings, and the anti-alias implementation. Physical tasks store $15\times3$ windows, while audio-envelope tasks store a separate 16-value trace; the paths are not concatenated. Benchmarking stores exact partition membership before fitting. Classical models store serialized estimators; neural models store weights and histories; \core{} stores 31 measurement features, Born entropy, and five mixedness values per window; \system{} stores its serialized controller and a JSON manifest containing the regime, threshold/support or $C$/CV score, expert order, and the explicit field \texttt{test\_labels\_used\_for\_fitting: false}.

The manuscript build regenerates the unified plots and tables before running \texttt{pdflatex}, \texttt{bibtex}, and two final \texttt{pdflatex} passes. Results such as the HARSense RF accuracy (91.89\%) and HTAD Q-MUSE accuracy (60.48\%) are inlined from the original ledgers; every new common-protocol table row is emitted from the portable nine-task summary.

\section{Complete Physical and Advanced Feature Dictionary}
\label{app:feature-dictionary}

This section defines every value in the physical 80-feature bank. Let $N=15$, $f_s=5$~Hz, $\Delta t=1/f_s$, and $n\in\{0,\ldots,N-1\}$. Define
\begin{equation}
m_n=\sqrt{x_n^2+y_n^2+z_n^2},\qquad
\mathcal S=\{x,y,z,m\}.
\label{eq:feature-signals}
\end{equation}
Every calculation uses the observed 15 positions; interpolation never creates feature observations.

\paragraph{Forty-eight axis and magnitude statistics.}
For each $s\in\mathcal S$, Q-MUSE computes the following 12 standard time-domain descriptors, commonly used in accelerometer activity recognition~\cite{khan2014sensorfusion,straczkiewicz2021harreview}:
\begin{align}
\mu_s&=N^{-1}\sum_ns_n,\nonumber\\
\sigma_s&=\sqrt{N^{-1}\sum_n(s_n-\mu_s)^2},\nonumber\\
s_{\min}&=\min_ns_n,\qquad s_{\max}=\max_ns_n,\nonumber\\
R_s&=s_{\max}-s_{\min},\nonumber\\
\operatorname{Med}_s&=Q_{0.50}(s),\nonumber\\
q_{25,s}&=Q_{0.25}(s),\qquad q_{75,s}=Q_{0.75}(s),\nonumber\\
\operatorname{IQR}_s&=q_{75,s}-q_{25,s},\nonumber\\
\operatorname{RMS}_s&=\sqrt{N^{-1}\sum_ns_n^2},\nonumber\\
\operatorname{MA}_s&=N^{-1}\sum_n|s_n|,\nonumber\\
\operatorname{MCR}_s&=\frac{1}{N-1}\sum_{n=1}^{N-1}
\mathbf1[\operatorname{sgn}_-(s_n-\mu_s)\ne{}\nonumber\\
&\hspace{7em}\operatorname{sgn}_-(s_{n-1}-\mu_s)].
\label{eq:feature-statistics}
\end{align}
$Q_p$ is the empirical percentile and $\operatorname{sgn}_-(v)=\mathbf1[v<0]$. Expanding Eq.~\ref{eq:feature-statistics} over four signals gives $12\times4=48$ features: 36 axis and 12 magnitude statistics. Offset/quantiles describe gravity projection and posture; dispersion, RMS, and mean absolute level describe motion amplitude; MCR describes coarse oscillation.

\paragraph{Twelve dynamics.}
For each $s\in\mathcal S$, let $d_{s,n}=f_s(s_n-s_{n-1})$ for $n=1,\ldots,N-1$ and $c_{s,n}=s_n-\mu_s$. Finite-difference jerk and autocorrelation are established time-domain motion descriptors~\cite{straczkiewicz2021harreview}:
\begin{align}
J_{\mathrm{MA},s}&=(N-1)^{-1}\sum_{n=1}^{N-1}|d_{s,n}|,\nonumber\\
J_{\mathrm{RMS},s}&=\sqrt{(N-1)^{-1}\sum_{n=1}^{N-1}d_{s,n}^2},\nonumber\\
\rho_{1,s}&=
\frac{\sum_{n=0}^{N-2}c_{s,n}c_{s,n+1}}
{\sum_{n=0}^{N-1}c_{s,n}^2}.
\label{eq:feature-dynamics}
\end{align}
We set $\rho_{1,s}=0$ if its denominator is at most $10^{-12}$. Equation~\ref{eq:feature-dynamics} expands to $3\times4=12$ features.

\paragraph{Eight coupling and whole-vector features.}
For $a,b\in\{x,y,z\}$, Pearson coupling and mean-absolute tilt are
\begin{align}
\rho_{ab}&=\frac{\sum_n(a_n-\mu_a)(b_n-\mu_b)}
{\sqrt{\sum_n(a_n-\mu_a)^2\sum_n(b_n-\mu_b)^2}},\nonumber\\
T_{ab}&=N^{-1}\sum_n|\operatorname{atan2}(b_n,a_n+\epsilon)|,
\qquad \epsilon=10^{-12}.
\label{eq:feature-coupling}
\end{align}
We compute $\rho_{xy},\rho_{xz},\rho_{yz}$ and $T_{xy},T_{xz},T_{yz}$; constant-axis correlations are defined as zero. Correlation and signal-magnitude features are standard orientation/coupling summaries in wearable activity recognition~\cite{khan2014sensorfusion}. The remaining two features are
\begin{align}
\operatorname{SMA}&=N^{-1}\sum_n(|x_n|+|y_n|+|z_n|),\nonumber\\
\operatorname{AUC}_m&=\Delta t\left(\tfrac12m_0+
\sum_{n=1}^{N-2}m_n+\tfrac12m_{N-1}\right).
\label{eq:feature-vector}
\end{align}

\paragraph{Twelve robust rhythm features.}
Let $c_n=m_n-\operatorname{Med}(m)$, $\operatorname{MAD}=\operatorname{Med}(|c|)$, and
\begin{equation}
h=\max(3\times1.4826\operatorname{MAD},10^{-6}),\qquad
a_n=\mathbf1[|c_n|>h].
\label{eq:feature-active-mask}
\end{equation}
The median/MAD threshold limits self-inflation by a few active samples~\cite{hampel1986robust}. Let $\mathcal R_1$ and $\mathcal R_0$ be the lengths of contiguous one-runs and zero-runs in $a$. Six event/run features are
\begin{align}
N_{\rm event}&=|\mathcal R_1|,&F_{\rm active}&=N^{-1}\sum_na_n,\nonumber\\
L_{1,\rm mean}&=f_s^{-1}\operatorname{mean}(\mathcal R_1),&
L_{1,\max}&=f_s^{-1}\max(\mathcal R_1),\nonumber\\
L_{0,\rm mean}&=f_s^{-1}\operatorname{mean}(\mathcal R_0),&
L_{0,\max}&=f_s^{-1}\max(\mathcal R_0),
\label{eq:feature-runs}
\end{align}
with empty-run statistics defined as zero. These describe coarse active/pause structure of the kind exploited in low-rate rhythm inference~\cite{yao2024watch}.

For $e_n=c_n^2$, split the ordered window into four contiguous, near-equal chunks $C_1,\ldots,C_4$ and define three cumulative energy shares
\begin{equation}
D_k=\frac{\sum_{r=1}^{k}\sum_{n\in C_r}e_n}
{\max(\sum_ne_n,10^{-12})},\qquad k\in\{1,2,3\}.
\label{eq:feature-cdp}
\end{equation}
They report energy accumulated by approximately 25\%, 50\%, and 75\% of elapsed time, not spectral resolution. The final three rhythm descriptors are
\begin{align}
C_I&=\sum_{n=1}^{N-1}\mathbf1[\operatorname{sgn}_-(c_n)\ne
\operatorname{sgn}_-(c_{n-1})],\nonumber\\
\beta_e&=\frac{\sum_n(t_n-\bar t)(e_n-\bar e)}
{\sum_n(t_n-\bar t)^2},\qquad t_n=n/f_s,\nonumber\\
I_P&=\begin{cases}
f_s^{-1}\operatorname{mean}(p_{r+1}-p_r),&|\mathcal P|\ge2,\\
0,&|\mathcal P|<2,
\end{cases}
\label{eq:feature-rhythm-final}
\end{align}
where $\mathcal P=(p_1,\ldots)$ contains indexes satisfying $m_p>m_{p-1}$ and $m_p\ge m_{p+1}$. Equations~\ref{eq:feature-runs}--\ref{eq:feature-rhythm-final} yield 12 rhythm features. Together, Eqs.~\ref{eq:feature-statistics}, \ref{eq:feature-dynamics}, \ref{eq:feature-coupling}, \ref{eq:feature-vector}, and \ref{eq:feature-runs}--\ref{eq:feature-rhythm-final} define all $48+12+8+12=80$ physical candidates exactly.

\paragraph{Explicit 80-coordinate equation ledger.}
For avoidance of doubt, let $\vect F=(F_1,\ldots,F_{80})$ be the extractor output in its stored order. Define the four equation blocks
\begin{align}
\vect\phi_{\rm stat}(s)=(&\mu_s,\sigma_s,s_{\min},s_{\max},R_s,
\operatorname{Med}_s,\nonumber\\
&q_{25,s},q_{75,s},\operatorname{IQR}_s,
\operatorname{RMS}_s,\operatorname{MA}_s,\operatorname{MCR}_s),
\label{eq:feature-block-stat}\\
\vect\phi_{\rm dyn}(s)=(&J_{\mathrm{MA},s},J_{\mathrm{RMS},s},\rho_{1,s}),
\label{eq:feature-block-dyn}\\
\vect\phi_{\rm coup}=(&\rho_{xy},\rho_{xz},\rho_{yz},T_{xy},T_{xz},T_{yz},\nonumber\\
&\operatorname{SMA},\operatorname{AUC}_m),
\label{eq:feature-block-coup}\\
\vect\phi_{\rm rhythm}=(&N_{\rm event},F_{\rm active},L_{1,\rm mean},L_{1,\max},
L_{0,\rm mean},L_{0,\max},\nonumber\\
&D_1,D_2,D_3,C_I,\beta_e,I_P).
\label{eq:feature-block-rhythm}
\end{align}
Every symbol on the right-hand sides has its numerical equation above. The 80 individual coordinates are then assigned explicitly by
\begin{align}
F_{1:12}&=\vect\phi_{\rm stat}(x),&
F_{13:24}&=\vect\phi_{\rm stat}(y),\nonumber\\
F_{25:36}&=\vect\phi_{\rm stat}(z),&
F_{37:48}&=\vect\phi_{\rm stat}(m),\nonumber\\
F_{49:51}&=\vect\phi_{\rm dyn}(x),&
F_{52:54}&=\vect\phi_{\rm dyn}(y),\nonumber\\
F_{55:57}&=\vect\phi_{\rm dyn}(z),&
F_{58:60}&=\vect\phi_{\rm dyn}(m),\nonumber\\
F_{61:68}&=\vect\phi_{\rm coup},&
F_{69:80}&=\vect\phi_{\rm rhythm}.
\label{eq:feature-all-80}
\end{align}
Thus $F_1$--$F_{36}$ are the 12 named statistics for $x,y,z$, $F_{37}$--$F_{48}$ are their magnitude counterparts, $F_{49}$--$F_{60}$ are the four signal-specific dynamics triples, $F_{61}$--$F_{68}$ are the six coupling plus two whole-vector equations, and $F_{69}$--$F_{80}$ are the 12 rhythm equations. Equation~\ref{eq:feature-all-80} is the one-to-one index map used by the feature-selection code; no additional or implicit feature is present.

The cross-domain transfer tasks use a stored scalar trace $\vect v=(v_0,\ldots,v_{L-1})$ with $L=16$ and $f_s=5$~Hz. This interface is distinct from the $N=15$ observed positions in each physical three-second accelerometer window. These descriptors are deterministic transforms of the 16-value audio trace; they do not create new sensor measurements and are not quantum measurements. Let $A_j$ denote \texttt{advanced\_$j$} with a zero-padded three-digit index, let $\epsilon=10^{-12}$, and define
\begin{equation}
\bar v=L^{-1}\sum_{n=0}^{L-1}v_n,\quad
c_n=v_n-\bar v,\quad
\delta_n=v_n-v_{n-1},\quad a_n=|v_n|.
\label{eq:advanced-base}
\end{equation}
Unless stated otherwise, mean, standard deviation, and variance use the population normalizations implemented by NumPy.

\paragraph{Classic statistics and nonlinear descriptors ($A_0$--$A_{21}$).}
Let $\sigma_v=\sqrt{L^{-1}\sum_nc_n^2}$, $a_{\max}=\max_na_n$, and $Q_p(v)$ be the empirical percentile. Let $\mathcal R_-$ contain the lengths of runs satisfying $v_n<\bar v-3\sigma_v$. The first six descriptors are
\begin{align}
A_0&=\begin{cases}
|\mathcal R_-|^{-1}\sum_{r\in\mathcal R_-}r/f_s,&|\mathcal R_-|>0,\\
0,&|\mathcal R_-|=0,
\end{cases}\nonumber\\
A_1&=\frac{\max_n v_n-\min_n v_n}{|\bar v|+10^{-6}},\nonumber\\
A_2&=\frac{\sum_n n a_n}{\sum_na_n+\epsilon},\nonumber\\
n_q&=\begin{cases}
\min\{n:a_n\ge q a_{\max}\},&a_{\max}>0,\\
0,&a_{\max}=0,
\end{cases}\nonumber\\
A_3&=\frac{n_{0.9}-n_{0.1}}{L},\nonumber\\
\widetilde p_n&=\frac{\max(a_n/(\sum_ra_r+\epsilon),\epsilon)}
{\sum_j\max(a_j/(\sum_ra_r+\epsilon),\epsilon)},\nonumber\\
A_4&=-\sum_n\widetilde p_n\log\widetilde p_n,\nonumber\\
A_5&=\operatorname{std}(\delta_1,\ldots,\delta_{L-1}).
\label{eq:advanced-classic-a}
\end{align}
For central moments $m_k=L^{-1}\sum_nc_n^k$, the implementation uses bias-corrected sample skewness and Fisher kurtosis:
\begin{align}
A_6&=\frac{\sqrt{L(L-1)}}{L-2}\frac{m_3}{m_2^{3/2}},\nonumber\\
A_7&=\frac{L-1}{(L-2)(L-3)}
\left[(L+1)\left(\frac{m_4}{m_2^2}-3\right)+6\right],\nonumber\\
A_8&=\bar v,\qquad A_9=\sigma_v,\nonumber\\
A_{10}&=\sum_{n=1}^{L-1}\mathbf1[\operatorname{sgn}(c_n)\ne
\operatorname{sgn}(c_{n-1})],\nonumber\\
A_{11}&=L^{-1}\sum_n\mathbf1[v_n<Q_{0.20}(v)].
\label{eq:advanced-classic-b}
\end{align}
Undefined skewness, kurtosis, and correlations for constant inputs are stored as zero. For $D_{ij}=|v_i-v_j|$, $\tau_R=L^{-2}\sum_{ij}D_{ij}+\epsilon$, $R_{ij}=\mathbf1[D_{ij}<\tau_R]$, and $r_i=\sum_jR_{ij}$,
\begin{align}
A_{12}&=L^{-2}\sum_{ij}R_{ij},\nonumber\\
A_{13}&=L^{-1}\sum_iR_{ii},\nonumber\\
A_{14}&=\operatorname{std}(r_0,\ldots,r_{L-1}),\nonumber\\
A_{15}&=\operatorname{std}_{1\le n<L}
\log\!\left(\max(|\delta_n|,10^{-8})\right).
\label{eq:advanced-recurrence-summary}
\end{align}

For detrended-fluctuation scale $s$, form $y_n=\sum_{j=0}^{n}c_j$, split $y$ into $M_s=\lfloor L/s\rfloor$ complete segments, fit a least-squares line $\widehat y_{s,r}$ within each segment, and set
\begin{equation}
\operatorname{DFA}_s=
\begin{cases}
M_s^{-1}\sum_{r=0}^{M_s-1}
\sqrt{s^{-1}\sum_{k=0}^{s-1}(y_{rs+k}-\widehat y_{s,r,k})^2},&M_s\ge1,\\
0,&M_s=0.
\end{cases}
\label{eq:advanced-dfa}
\end{equation}
Then
\begin{align}
(A_{16},A_{17},A_{18},A_{19})
&=(\operatorname{DFA}_4,\operatorname{DFA}_8,
\operatorname{DFA}_{16},\operatorname{DFA}_{32}),\nonumber\\
A_{20}&=\sqrt{\tfrac12\operatorname{Var}(\delta)},\nonumber\\
A_{21}&=\sqrt{\max\!\left(\epsilon,
2\operatorname{Var}(v)-\tfrac12\operatorname{Var}(\delta)\right)}.
\label{eq:advanced-dfa-poincare-map}
\end{align}

\paragraph{Morlet-wavelet descriptors ($A_{22}$--$A_{81}$).}
For scales $s\in\{1,\ldots,30\}$, let $h_s=\max(4,\lceil5s\rceil)$ and, for $k=-h_s,\ldots,h_s$, define the real Morlet vector
\begin{equation}
\begin{aligned}
q_{s,k}&=s^{-1/2}\cos(5k/s)e^{-k^2/(2s^2)},\\
\psi_{s,k}&=\frac{q_{s,k}-\overline q_s}
{\sqrt{\sum_j(q_{s,j}-\overline q_s)^2}+\epsilon}.
\end{aligned}
\label{eq:advanced-morlet}
\end{equation}
Let $C_{s,n}$ be the centered length-$L$ crop of the full convolution of $v$ with the reversed $\psi_s$. The 60 wavelet coordinates are
\begin{align}
A_{21+s}&=L^{-1}\sum_{n=0}^{L-1}|C_{s,n}|,
&&s=1,\ldots,30,\nonumber\\
A_{51+s}&=\sqrt{L^{-1}\sum_{n=0}^{L-1}
\left(|C_{s,n}|-\overline{|C_s|}\right)^2},
&&s=1,\ldots,30.
\label{eq:advanced-cwt-map}
\end{align}
Thus $A_{22}$--$A_{51}$ are mean absolute CWT responses and $A_{52}$--$A_{81}$ are their standard deviations, both ordered by scale.

\paragraph{Spectrum and mutual information ($A_{82}$--$A_{97}$).}
Let $M=2^{\lceil\log_2\max(256,L)\rceil}=256$ and
\begin{equation}
X_k=\sum_{n=0}^{L-1}c_ne^{-2\pi i kn/M},\qquad
P_k=|X_k|^2/M,\qquad f_k=kf_s/M.
\label{eq:advanced-spectrum}
\end{equation}
For the half-open bands
\[
\mathcal B=([0,.2),[.2,.5),[.5,1),[1,1.8),[1.8,2.51)),
\]
define normalized band powers
\begin{equation}
\begin{aligned}
B_b&=\frac{\sum_{k:f_k\in\mathcal B_b}P_k}
{\sum_{r=1}^{5}\sum_{k:f_k\in\mathcal B_r}P_k+\epsilon},\\
(A_{82},\ldots,A_{86})&=(B_1,\ldots,B_5).
\end{aligned}
\label{eq:advanced-bandpower}
\end{equation}
With $p_k=P_k/(\sum_jP_j+\epsilon)$, let $k^*$ be the first bin for which $\sum_{j\le k^*}p_j\ge.95$, or the highest bin if none exists. Then
\begin{align}
A_{87}&=\sum_k f_kp_k,\nonumber\\
A_{88}&=\sqrt{\sum_k(f_k-A_{87})^2p_k},\nonumber\\
A_{89}&=f_{k^*},\nonumber\\
A_{90}&=\frac{\exp(K^{-1}\sum_k\log(P_k+\epsilon))}
{K^{-1}\sum_kP_k+\epsilon},
\label{eq:advanced-spectral-summary}
\end{align}
where $K$ is the number of nonnegative Fourier bins.

For lag $\ell$, a $16\times16$ histogram of $(c_n,c_{n+\ell})$ gives joint masses $p^{(\ell)}_{ab}$ and marginals $p^{(\ell)}_{a\cdot},p^{(\ell)}_{\cdot b}$. Define
\begin{align}
I_\ell&=\sum_{a,b}p^{(\ell)}_{ab}
\log\frac{p^{(\ell)}_{ab}+\epsilon}
{(p^{(\ell)}_{a\cdot}+\epsilon)(p^{(\ell)}_{\cdot b}+\epsilon)},\nonumber\\
A_{90+\ell}&=I_\ell,\qquad \ell=1,\ldots,5.
\label{eq:advanced-lag-mi}
\end{align}
Let $\ell^*$ be the first $\ell\in\{2,3,4\}$ with $I_\ell<I_{\ell-1}$ and $I_\ell<I_{\ell+1}$, or zero if none exists. If $\widehat\beta_I$ is the least-squares slope of $(\ell,I_\ell)_{\ell=1}^{5}$, then
\begin{equation}
A_{96}=\ell^*,\qquad A_{97}=\widehat\beta_I.
\label{eq:advanced-mi-summary}
\end{equation}

\paragraph{Recurrence-quantification descriptors ($A_{98}$--$A_{103}$).}
Embed $z_i=(c_i,c_{i+1})$ for $i=0,\ldots,L-2$. With $d_{ij}=\|z_i-z_j\|_2$, define
\begin{equation}
R^{(2)}_{ij}=\mathbf1[d_{ij}<\operatorname{Med}_{r,s}(d_{rs})+10^{-6}],
\qquad R^{(2)}_{ii}=0.
\label{eq:advanced-rqa-matrix}
\end{equation}
Let $\mathcal L_D$ and $\mathcal L_V$ contain all positive run lengths along diagonals and columns, respectively; use the singleton $\{0\}$ if a set is empty. The six coordinates are
\begin{align}
A_{98}&=\operatorname{mean}_{ij}R^{(2)}_{ij},\nonumber\\
A_{99}&=\frac{\sum_{d\in\mathcal L_D}d\,\mathbf1[d\ge2]}
{\sum_{d\in\mathcal L_D}d+\epsilon},&
A_{100}&=\operatorname{mean}(\mathcal L_D),\nonumber\\
A_{101}&=\max(\mathcal L_D),&
A_{102}&=\frac{\sum_{v\in\mathcal L_V}v\,\mathbf1[v\ge2]}
{\sum_{v\in\mathcal L_V}v+\epsilon},\nonumber\\
A_{103}&=\operatorname{mean}(\mathcal L_V).
\label{eq:advanced-rqa-map}
\end{align}

\paragraph{Visibility-graph descriptors ($A_{104}$--$A_{108}$).}
The natural visibility graph has an undirected edge $(i,j)$, $i<j$, when
\begin{equation}
v_k<v_i+(v_j-v_i)\frac{k-i}{j-i}
\quad\text{for every }i<k<j.
\label{eq:advanced-visibility-edge}
\end{equation}
Let $d_i$ be node degree, $E_i$ the number of edges among node $i$'s neighbors, $C_i=2E_i/[d_i(d_i-1)]$ (zero when $d_i<2$), and $\operatorname{dist}(i,j)$ the shortest-path distance. Let $V_i$ be the reached vertex set, including $i$ itself. Then
\begin{align}
A_{104}&=L^{-1}\sum_id_i,\nonumber\\
A_{105}&=L^{-1}\sum_iC_i,\nonumber\\
A_{106}&=\operatorname{Corr}_{(i,j)\in E}(d_i,d_j),\nonumber\\
A_{107}&=L^{-1}\sum_i
\operatorname{mean}_{j\in V_i}\operatorname{dist}(i,j).
\label{eq:advanced-visibility-summary}
\end{align}
For positive degrees with at least three distinct values, let $q(d)$ be their empirical frequency and let $\widehat\beta_G$ be the least-squares slope of $\log q(d)$ on $\log d$; otherwise set $\widehat\beta_G=0$. The final graph descriptor is
\begin{equation}
A_{108}=-\widehat\beta_G.
\label{eq:advanced-visibility-exponent}
\end{equation}

\paragraph{Peak-interval descriptors ($A_{109}$--$A_{114}$).}
Let $\tau_P=Q_{0.75}(c)$ and let $\mathcal P=(p_1,\ldots,p_R)$ contain interior indexes satisfying $c_p>\tau_P$, $c_p>c_{p-1}$, and $c_p>c_{p+1}$. If $R<2$, set $A_{109:114}=0$. Otherwise define $\Delta_r=(p_{r+1}-p_r)/f_s$, $g_r=\Delta_{r+1}-\Delta_r$, and histogram counts $h_b$ using $\min(10,R-1)$ bins. Then
\begin{align}
A_{109}&=\operatorname{mean}(\Delta),\nonumber\\
A_{110}&=\operatorname{std}(\Delta),\nonumber\\
A_{111}&=\begin{cases}
\sqrt{\operatorname{mean}(g^2)},&|g|>0,\\
0,&|g|=0,
\end{cases}\nonumber\\
A_{112}&=\begin{cases}
\operatorname{mean}\mathbf1[|g|>.02],&|g|>0,\\
0,&|g|=0,
\end{cases}\nonumber\\
A_{113}&=\frac{\operatorname{std}(\Delta)}
{\operatorname{mean}(\Delta)+\epsilon},\nonumber\\
A_{114}&=\frac{\sum_bh_b}{\max_bh_b+\epsilon}.
\label{eq:advanced-interval-map}
\end{align}

\paragraph{Multiscale entropy and autocorrelation ($A_{115}$--$A_{123}$).}
For scale $s\in\{1,\ldots,6\}$, retain the first $s\lfloor L/s\rfloor$ centered values and average each consecutive block of $s$ samples to obtain $u^{(s)}$. For embedding length $r$, let $T_i^{(r)}=(u_i,\ldots,u_{i+r-1})$, radius $\eta_s=.15(\operatorname{std}(u^{(s)})+\epsilon)$, and
\begin{equation}
M_r^{(s)}=
\frac{\sum_{i<j}\mathbf1[\|T_i^{(r)}-T_j^{(r)}\|_\infty\le\eta_s]}
{\binom{|T^{(r)}|}{2}+\epsilon}.
\label{eq:advanced-template-match}
\end{equation}
The sample entropy at scale $s$ and its index map are
\begin{align}
\operatorname{SampEn}_s
&=-\log\frac{M_3^{(s)}+\epsilon}{M_2^{(s)}+\epsilon},\nonumber\\
A_{114+s}&=\begin{cases}
\operatorname{SampEn}_s,&|u^{(s)}|\ge4,\\
0,&|u^{(s)}|<4.
\end{cases}
\label{eq:advanced-mse-map}
\end{align}
Finally, with $D_c=\sum_nc_n^2+\epsilon$,
\begin{equation}
A_{120+\ell}=\frac{\sum_{n=0}^{L-\ell-1}c_nc_{n+\ell}}{D_c},\qquad
\ell=1,2,3.
\label{eq:advanced-autocorrelation-map}
\end{equation}

\paragraph{Triangular log-power filterbank ($A_{124}$--$A_{155}$).}
Using the spectrum in Eq.~\ref{eq:advanced-spectrum}, let $e_j=j(f_s/2)/33$ for $j=0,\ldots,33$. For band $b=0,\ldots,31$, define
\begin{align}
w_{b}(f)&=\begin{cases}
(f-e_b)/(e_{b+1}-e_b),&e_b\le f\le e_{b+1},\\
(e_{b+2}-f)/(e_{b+2}-e_{b+1}),&e_{b+1}<f\le e_{b+2},\\
0,&\text{otherwise},
\end{cases}\nonumber\\
\widetilde w_{b,k}&=\frac{w_b(f_k)}
{\sum_jw_b(f_j)+\epsilon}.
\label{eq:advanced-filterbank-weight}
\end{align}
The final 32 coordinates are
\begin{equation}
A_{124+b}=\log\!\left(1+\sum_k\widetilde w_{b,k}P_k\right),\qquad b=0,\ldots,31.
\label{eq:advanced-filterbank-map}
\end{equation}

{\sloppy
Equations~\ref{eq:advanced-classic-a}--\ref{eq:advanced-filterbank-map}
define every \texttt{advanced\_000}--\texttt{advanced\_155} coordinate used in
Appendix~\ref{app:selected20}. The block map is $A_{0:81}$ classic/nonlinear/wavelet,
$A_{82:123}$ spectral/complexity, and $A_{124:155}$ filterbank. Each block is
cast to 32-bit floating point; any NaN or positive/negative infinity is stored
as zero. For example, \texttt{advanced\_008}$=A_8$ is the trace mean,
\texttt{advanced\_021}$=A_{21}$ is Poincar\'e SD2,
\texttt{advanced\_024}$=A_{24}$ is the mean absolute scale-3 Morlet response,
\texttt{advanced\_091}$=A_{91}$ is lag-1 mutual information,
\texttt{advanced\_105}$=A_{105}$ is mean visibility-graph clustering, and
\texttt{advanced\_151}$=A_{151}$ is triangular log-power band 27.
\par}

For HARSense, HTAD, and EmoWear, the 80-candidate bank is the physical extractor output. For the envelope-based tasks, the frozen 80-candidate bank is the training-MI shortlist selected from the complete 518-coordinate representation; TAPS uses the throat-accelerometer envelope, while AudioMNIST and Speech Commands use acoustic microphone envelopes.

\section{Selection and Training Protocol}
\label{app:training-protocol}

The frozen feature-selection and training pipeline follows the modality-specific deterministic sequence below. Appendix Table~\ref{tab:config-main} summarizes the corresponding optimization controls.

\begin{enumerate}
  \item Construct features without labels. For HARSense, HTAD, and EmoWear, compute the fixed 80-coordinate physical bank. For AudioMNIST and Speech Commands, compute the separate 518-coordinate acoustic audio-envelope bank from the stored 16-value trace; for TAPS, compute the same 518-coordinate bank from the stored throat-accelerometer envelope trace.
  \item For a physical task, estimate mutual information on training windows using seed 42 and take the fixed quota $(6,4,4,2,4)$ in descending score order for axis, magnitude, dynamics, coupling, and rhythm, yielding $X_{20}$.
  \item For an envelope-based task, rank all 518 coordinates using training-only mutual information, freeze the top 80, rerank that shortlist to freeze $X_{20}$, and rerank $X_{20}$ to freeze the five circuit inputs. No physical group quota is applied to an envelope task.
  \item For a physical task, compute five 20-dimensional ranking vectors using mutual information, ANOVA, RF impurity, L1 logistic magnitude, and bootstrap stability. Convert each to a $[0,1]$ rank score, average them, and freeze the top five circuit inputs.
  \item Restrict all subsequent scalar-feature models to the frozen $X_{20}$ and $X_5$ interfaces. Fit standardization moments using training examples only when a model requires scaling. The HARSense/HTAD harness fits logistic regression, RF, XGBoost, feature and kinematic-auxiliary MLPs, and its declared raw-sequence neural experts. The seven-task cross-dataset harness fits logistic regression, RF, ExtraTrees, and a feature MLP; it does not silently substitute those models for XGBoost or the raw-sequence experts.
  \item Fit components using the declared training grouping unit: participants, speakers, repetitions, sentences, official speaker hashes, or trials as specified in Appendix~\ref{app:splits}. Select Q-core and C-core checkpoints by lowest validation NLL and fit the single \core{} evidence scale by validation NLL.
  \item Fit \system{} on validation probability matrices, the matched-control probability, and quantum measurement statistics. Select the guarded regime when $n_v<100$ and the standardized controller otherwise; fit the no-Q replacement and persist both manifests.
  \item Freeze the implemented pipeline, produce test probabilities without passing labels, then derive top-$k$, macro-F1, NLL, Brier, ECE, confusion, recall, and error-detection metrics from that matrix.
\end{enumerate}

\section{Metric Definitions and Claim Boundaries}
\label{app:metrics-claims}

For probabilities $p_{ik}$ and labels $y_i$, top-$r$ accuracy is
\begin{equation}
 \operatorname{Top}_r=\frac{1}{n}\sum_{i=1}^n
 \mathbf{1}\!\left[y_i\in\operatorname{argsort}_r(\vect{p}_i)\right].
\end{equation}
NLL is $-n^{-1}\sum_i\log p_{i,y_i}$; multiclass Brier is $n^{-1}\sum_{i,k}(p_{ik}-\mathbf{1}[y_i=k])^2$. ECE partitions maximum confidence into bins and accumulates mass times the absolute accuracy--confidence gap. Error-detection AUROC ranks $\widehat y_i\ne y_i$. Classical base components use normalized predictive entropy. \core{} uses the combined score $(u_E+u_M)/2$ stated in Section~\ref{subsubsec:DualtowerQcore}, where $u_M$ is defined by Eq.~\ref{eq:uncertainty-measurements}. \system{} averages fused normalized predictive entropy and Q-core measurement uncertainty.

Accordingly, the reported leaderboard results are reproducible within the frozen protocol but do not establish universal or confirmatory superiority. Stronger causal or generalization claims would require nested participant cross-fitting, repeated split/seed analysis, and external native-rate validation.

\section{Class-Wise Supporting Results}
\label{app:classwise}

Aggregate accuracy conceals collapse of particular activities, speakers, demographic groups, keywords, or affect bins. Table~\ref{tab:app-recall} therefore summarizes the minimum, median, and maximum per-class recall for both the fixed random-forest anchor and \system{} on every task, and names the weakest \system{} class.

\begin{table*}[!ht]
\centering
\caption{Per-class recall distribution across every task (\%). Arrows give the preferred direction; bold compares the fixed random-forest anchor and full-\system{} minimum, median, and maximum recall component-wise within each task. The weakest full-\system{} class is reported explicitly.}
\label{tab:app-recall}
\scriptsize
\begin{tabular}{@{}lrrrll@{}}
\toprule
Task & $K$ & Base min/med/max $\uparrow$ & Q min/med/max $\uparrow$ & Weakest Q class & Recall $\uparrow$ \\
\midrule
HARSense & 6 & \best{50.0}/\best{100.0}/\best{100.0} & \best{50.0}/\best{100.0}/\best{100.0} & downstairs & \best{50.0} \\
HTAD & 7 & 0.0/24.1/\best{100.0} & \best{1.9}/\best{88.5}/\best{100.0} & mop\_floor & \best{1.9} \\
AudioMNIST digit & 10 & \best{16.0}/\best{49.3}/\best{83.5} & 6.5/45.5/69.0 & 7 & 6.5 \\
AudioMNIST speaker & 10 & \best{21.0}/\best{43.0}/62.0 & 11.0/\best{43.0}/\best{63.0} & 01 & 11.0 \\
AudioMNIST gender & 2 & \best{59.0}/\best{65.9}/\best{72.8} & 28.6/43.9/59.2 & male & 28.6 \\
TAPS speaker & 10 & \best{15.0}/\best{40.0}/90.0 & 0.0/25.0/\best{100.0} & p26 & 0.0 \\
TAPS gender & 2 & 31.0/50.0/69.0 & \best{73.0}/\best{85.5}/\best{98.0} & male & \best{73.0} \\
Speech Commands & 6 & \best{28.7}/41.3/68.0 & 24.7/\best{43.7}/\best{73.3} & left & 24.7 \\
EmoWear valence & 3 & \best{40.0}/48.8/53.7 & 7.3/\best{51.2}/\best{87.5} & neutral & 7.3 \\
\bottomrule
\end{tabular}
\end{table*}
\FloatBarrier

For deployment, macro-F1 and minimum class recall should accompany top-$k$. HARSense has a strong median but a 50\% weakest class; HTAD and TAPS speaker approach total collapse on at least one class. AudioMNIST gender and EmoWear reveal substantial group/bin asymmetry. These failures remain visible even when top-3 or top-5 is high.

\section{Five-Feature Circuit Inputs and Selection Audit}
\label{app:circuit-inputs}

Table~\ref{tab:circuit-inputs} in the main paper reports the five frozen inputs for every task. HARSense, HTAD, and EmoWear use interpretable motion statistics; audio tasks retain exact trace/interpolation, rhythm, and advanced-envelope identifiers from their reproducible feature cache. The names remain classical features until angle encoding in Eq.~\ref{eq:angles}.

As an independent audit within each task's frozen top-80 bank, the five HARSense inputs have mutual-information ranks $(6,2,3,15,4)$ and the HTAD inputs have ranks $(2,1,7,3,13)$. Most cross-domain inputs occupy ranks 1--5; Speech Commands includes rank 7. The lower-ranked physical inputs arise because consensus across ANOVA, forest, sparse-logistic, and bootstrap tests is not identical to univariate mutual-information order. This audit supports reproducibility, not statistical independence: Table~\ref{tab:ambiguity} shows moderate-to-high pairwise correlation among several selected inputs.

The cross-task view prevents a physical interpretation from being overgeneralized. Vertical offsets and tilt have plausible meanings for wearable motion, whereas indexed audio descriptors summarize envelopes rather than body dynamics. In every task the circuit acts on ordinary classical quantities; the quantum operations are the subsequent state preparation, rotations, CNOT entanglement, and measurement described in Section~\ref{sec:methodology}.

\paragraph{Supporting-test implication.}
Validation permutation is deliberately prevented from changing circuit inputs. Allowing it to do so would tune representation choice to one or two held-out participants, leaving no clean stopping/calibration set. Negative permutation values are reported rather than clipped, because they reveal instability. A larger study should estimate consensus and permutation distributions over outer participant folds, then test whether a core physical subset recurs across devices.
\end{document}